\documentclass[10pt]{article}
\usepackage[preprint]{tmlr}   

\usepackage{amsmath,amsfonts,bm}

\def\eqref#1{equation~\ref{#1}}

\def\1{\bm{1}}

\def\vv{{\bm{v}}}

\def\vx{{\bm{x}}}

\DeclareMathAlphabet{\mathsfit}{\encodingdefault}{\sfdefault}{m}{sl}
\SetMathAlphabet{\mathsfit}{bold}{\encodingdefault}{\sfdefault}{bx}{n}

\newcommand{\E}{\mathbb{E}}

\newcommand{\R}{\mathbb{R}}

\usepackage{hyperref}
\usepackage{url}
\usepackage{graphicx}
\usepackage{booktabs}
\usepackage{amsmath}
\usepackage{amssymb}
\usepackage{algorithm}
\usepackage{algpseudocode}
\usepackage{multirow}
\usepackage{physics}
\usepackage{xcolor}
\graphicspath{{figures_colored/}}

\newcommand{\Z}{\mathbb{Z}}
\newcommand{\auto}{\textsc{auto}}
\newcommand{\linear}{\textsc{linear}}
\newcommand{\none}{\textsc{none}}
\newcommand{\fplll}{\texttt{fplll}}
\newcommand{\fpylll}{\texttt{fpylll}}



\title{A Learning-Based Perspective on the Computational Cost of Post-Quantum Cryptanalysis}

\author{\name Soheil Zibakhsh\thanks{Corresponding author: \texttt{szibakhsh@ucsd.edu}\\GitHub Repository: \href{https://github.com/soheilzi/learned-bkz-pruning}{github.com/soheilzi/learned-bkz-pruning}} \qquad
              Pedram Aghazadeh \qquad
              Gabrielle De Micheli \qquad
              Farinaz Koushanfar \\
        \addr University of California San Diego}

\def\month{12}
\def\year{2026}
\def\openreview{\url{https://openreview.net/forum?id=XXXX}}

\begin{document}

\maketitle

\begin{abstract}
As the transition to post-quantum cryptography accelerates, recent advances in AI-assisted cryptanalysis have highlighted the importance of continually assessing its underlying mathematical assumptions and computational security. While recent efforts have investigated new theoretical attacks, we explore a complementary direction: using machine learning to improve established classical lattice-reduction algorithms. We study BKZ, a central lattice-reduction algorithm, 
whose enumeration-based implementation relies on pruning 
schedules traditionally optimized using analytical models of 
individual enumeration calls. Using policy-gradient optimization, 
we learn pruning schedules directly from measured BKZ runtime. 
On unseen Short Integer Solution (SIS) instances of dimensions 
80, 100, and 120, the learned schedules achieve average speedups 
of $1.28$, $1.14$, and $1.06$, respectively, over the best 
\fplll{} configurations selected across pruning strategies and 
block sizes. Learned pruning also complements a recent BKZ 
variant, yielding a $2.98$-fold speedup over its originally 
published unpruned configuration on the smallest instance family. 
Our runtime analysis shows that, in the experimental regime considered, basis maintenance can dominate enumeration costs, illustrating the limitations of optimizing enumeration in isolation. Although our experiments do not directly impact the 
security estimates of standardized cryptosystems, they demonstrate 
the potential of machine learning to uncover computational 
structure overlooked by analytical models and refine our 
understanding of the cost of classical cryptanalytic algorithms.
\end{abstract}

\section{Introduction}
\label{sec:intro}
The vulnerability of widely deployed public-key cryptosystems, 
including RSA, elliptic-curve Diffie--Hellman (ECDH), and the 
elliptic-curve digital signature algorithm (ECDSA), to quantum 
attacks has motivated a global transition to post-quantum 
cryptography (PQC). The increasing ability of artificial 
intelligence (AI) to contribute to mathematical discovery and 
cryptanalysis introduces further uncertainty into the long-term 
security of existing cryptosystems. These developments have 
reinforced the urgency of PQC adoption, with recent government 
and industry recommendations calling for an accelerated 
transition~\citep{nsa2026pqc,industry2026pqc}.

As the transition to PQC accelerates, understanding the long-term 
security of the mathematical assumptions underlying these 
cryptosystems becomes increasingly important. The security of 
NIST-standardized lattice-based cryptography is assessed against 
the best known attacks on variants of the Learning with Errors 
(LWE) and Short Integer Solution (SIS) 
problems~\citep{regev2009lattices,ajtai1996generating,albrecht2015concrete}. 
Recent work by Anthropic has demonstrated how AI-assisted 
mathematical discovery can challenge our understanding of these 
assumptions, introducing theoretically faster quantum algorithms 
for certain structured module-lattice 
problems~\citep{anthropic2026galactic}. Although these advances 
do not yield practical attacks against the standardized ML-KEM 
and ML-DSA parameter sets~\citep{cirg2026assessment}, they 
highlight the potential of AI to reshape our understanding 
of post-quantum security. While this recent work concerns the mathematical complexity of quantum attacks, a complementary question is whether machine learning can improve the empirical performance of the classical algorithms that inform concrete security estimates.

These estimates rely heavily on lattice basis reduction, 
particularly BKZ~\citep{schnorr1994lattice,chen2011bkz}, whose 
performance depends on algorithmic parameters often selected 
using analytical cost models. Meanwhile, machine learning 
has demonstrated the potential to improve classical algorithms: 
learned branching rules accelerate integer programming 
solvers~\citep{gasse2019exact,gupta2022lookback}, reinforcement 
learning has discovered new matrix multiplication 
algorithms~\citep{fawzi2022discovering}, and algorithm 
configuration methods optimize solver parameters against measured 
runtime~\citep{hutter2011sequential,lindauer2022smac3}. Within 
lattice cryptanalysis, machine learning has primarily been 
applied to attacking LWE 
directly~\citep{wenger2022salsa,li2023salsaverde,stevens2025salsafresca}, 
while attempts to learn lattice reduction strategies have 
encountered limitations in generalization or experimental 
scale~\citep{cheong2025investigating,malhou2026discovering}. 
In this work, we investigate a different direction: using 
learning from measured executions to revisit the classical 
algorithms underlying concrete post-quantum security estimates 
and uncover computational structure that existing analytical 
cost models may overlook.

We study this question through pruning schedule selection, 
a central algorithmic choice in enumeration-based BKZ.
BKZ reduces a lattice by repeatedly solving the shortest 
vector problem (SVP) on projected blocks of dimension $\beta$. For block sizes below the regime at which sieving becomes faster~\citep{albrecht2019general,albrecht2021lattice}, the SVP oracle utilizes enumeration, a depth-first search controlled by a \emph{pruning schedule}. This schedule specified bounds at each level of the search tree, reducing the number of explored nodes at the risk of missing the shortest vector~\citep{schnorr1995attacking,gama2010extreme}. Standard pruning schedules are derived from models of individual enumeration calls. \citet{gama2010extreme} provides both a linear schedule and a numerically optimized alternative, both of which are included in \fplll{}~\citep{fplll}. Inside BKZ, however, each oracle call involves additional computational work that these models do not account for. Moreover, BKZ does not necessarily require the shortest vector in a block, as finding any sufficiently shorter vector can improve the basis. Consequently, the relevant objective is the total runtime of BKZ, which is straightforward to measure but difficult to model analytically.

We therefore propose learning the schedule by directly optimizing the measured runtime of BKZ. We parameterize a family of monotone pruning schedules using a Gaussian search distribution, which we optimize with the score-function (REINFORCE) estimator~\citep{williams1992simple}. For a stateless Gaussian policy, this approach is closely related to evolution strategies and shares the score-function gradient estimator underlying natural evolution strategies~\citep{wierstra2014natural,sehnke2010parameter,salimans2017evolution}. To reduce variation across instances during training, each rollout runs BKZ twice on a fresh instance: once with the sampled schedule and once with \fplll{}'s table. We compare the learned schedules against the fastest \fplll{} configuration over strategy and block size, selected on validation instances, and test on unseen instances. On SIS lattices of dimension 80, 100 and 120, the learned schedules are on average $1.28$, $1.14$ and $1.06$ times faster. In contrast, a comparison at the learned schedule's own block size would have reported 2.3 to 3.2 times against \fplll's optimized table. A breakdown of BKZ's runtime helps explain these gains: enumeration accounts for a small fraction of the total runtime, while maintaining the basis after each insertion is the largest part. Depending on the instance family, the learned schedules reduce either the number of insertions or enumeration nodes.

\textbf{Contributions.}
\begin{itemize}
    \item \textbf{Learning pruning schedules for BKZ.}
    We introduce a policy-gradient approach to learning pruning 
    schedules directly from measured BKZ runtime, achieving average 
    speedups of $1.28$, $1.14$, and $1.06$ over the best \fplll{} 
    configurations on lattices of dimensions 80, 100, and 120, 
    respectively (Section~\ref{sec:exp-test}).

    \item \textbf{Understanding BKZ runtime.}
    We demonstrate that basis maintenance, rather than enumeration, 
    dominates BKZ runtime under efficient pruning schedules, revealing 
    computational trade-offs overlooked by enumeration-centric cost 
    models (Section~\ref{sec:exp-anatomy}).

    \item \textbf{Revisiting conventional pruning strategies.}
    We establish linear pruning as a strong practical baseline, 
    outperforming numerically optimized pruning across all three 
    instance families, and demonstrate the importance of jointly 
    selecting pruning schedules and block sizes 
    (Section~\ref{sec:exp-grid}).

    \item \textbf{Applicability beyond standard BKZ.}
    We demonstrate that learned pruning transfers to native BKZ 
    and complements recent advances in lattice reduction, achieving 
    a $2.98$-fold speedup over a previously proposed unpruned BKZ 
    variant (Section~\ref{sec:exp-native}).
\end{itemize}

Beyond pruning, our results demonstrate that learning from multiple instances can improve classical algorithms that lattice cryptanalysis relies on by identifying patterns that are difficult to capture through analytical models. We see this as a first step towards using machine learning to optimize and understand the algorithms behind post-quantum security estimates.

\section{Background}
\label{sec:background}

\subsection{Lattices, SVP and enumeration}
\label{sec:background-lattices}

An $n$-dimensional lattice $\Lambda \subset \R^m$ is the set of all integer combinations of $n$ linearly independent basis vectors $B=(\textbf{b}_1,\dots,\textbf{b}_n)$, defined as
$\Lambda(B)=\{\sum_{i=1}^n z_i \textbf{b}_i : z_i\in\Z\}$. Different bases can generate the same lattice if they are related by a unimodular transformation. The shortest vector problem (SVP) seeks a non-zero lattice vector with the smallest Euclidean norm $\lambda_1(\Lambda)$. For random lattices $\lambda_1$ can be \textit{estimated} using the asymptotic Gaussian heuristic, 
$\mathrm{gh}(\Lambda)=\sqrt{n/(2\pi e)}\,\det(\Lambda)^{1/n}$.

Let $\textbf{b}_1^*,\dots,\textbf{b}_n^*$ denote the Gram--Schmidt orthogonalization of $B$ and let $\pi_i$ represent the orthogonal projection onto $\mathrm{span}(\textbf{b}_1,\dots,\textbf{b}_{i-1})^\perp$.The goal of lattice basis reduction is to transform $B$ into a basis consisting of shorter and more orthogonal vectors while preserving the underlying lattice. The LLL~\citep{lenstra1982factoring} algorithm does so in polynomial time, while BKZ (Section~\ref{sec:background-bkz}) achieves stronger results at a higher computational cost.

Enumeration~\citep{kannan1983improved,fincke1985improved,schnorr1994lattice} solves SVP by performing a depth-first search over integer coefficient vectors to find lattice vectors of squared norm at most $r$, fixing coefficients in reverse order, and discarding a partial vector as soon as its projected squared norm exceeds $r$. The computational cost of enumeration is primarily determined by the number of nodes visited, with the time per node depending on the implementation.
\subsection{Pruning}
\label{sec:background-pruning}

Pruning reduces the cost of enumeration by replacing the single bound $r$ with a separate bound at each level of the search tree. Following \fplll's convention, a pruning schedule for a $d$-dimensional enumeration is represented by a vector $R=(R_0,\dots,R_{d-1})$ with $R_0=1\ge R_1\ge\dots\ge R_{d-1}>0$. A partial vector with $d-i$ fixed coordinates is discarded when its projected squared norm exceeds $R_i\, r$. Thus, $R_0$ applies to complete vectors while $R_{d-1}$ applies to the top of the search tree. By restricting the search at each level, pruning significantly reduces the number of explored nodes, but introduces a probability of missing the shortest vector. A shortest vector is found only if all its projections satisfy their corresponding bounds, resulting in a success probability $p<1$ while visiting a small fraction of the tree. We consider three standard pruning strategies available in \fplll{}:
\begin{itemize}
  \item \textbf{No pruning} (\none): All coefficients are set to $R_i=1$, leaving the search tree unpruned.
  
  \item \textbf{Linear pruning} (\linear): The coefficients follow $R_i=(d-i)/d$, so the squared bound increases linearly with the number of fixed coordinates~\citep{gama2010extreme}.
  
  \item \textbf{Optimized pruning} (\auto): The coefficients are optimized numerically to minimize the expected number of nodes per successful search, based on  a continuous model of the search tree~\citep{gama2010extreme}.  \fplll{} provides a precomputed table of these coefficients , generated using its \texttt{strategizer}~\citep{strategizer} on random $q$-ary lattices with dimensions matching the block size. For each block size, the table contains 21 entries corresponding to different enumeration radii near the squared Gaussian heuristic (ranging from 0.83 to 1.21 times its value, depending on the block size). Each entry targets a single-call success probability of approximately $0.52$ for finding the shortest vector. During BKZ, the coefficients are selected based on the ratio between the current enumeration radius and the block's Gaussian heuristic. For block sizes up 45, the table does not specify recursive pre-processing, meaning that \fplll's own BKZ~2.0 applies these coefficients to blocks preprocessed by LLL alone, consistent with our experiment setup.
\end{itemize}

The optimization model behind \auto{} focuses on minimizing enumeration nodes while maintaining a fixed probability of finding the shortest vector. However, BKZ only requires a vector shorter than the current first vector of the block to make progress, rather than necessarily finding the shortest one. Furthermore, each enumeration call involves additional computational work that is not captured by the node-count model. Optimizing the measured runtime of BKZ allows us to account for both differences.
\subsection{BKZ}
\label{sec:background-bkz}

BKZ~\citep{schnorr1994lattice,chen2011bkz} reduces a lattice basis by repeatedly applying SVP enumeration to projected blocks of size $\beta$ (Algorithm~\ref{alg:bkz}). The algorithm processes the basis sequentially, visiting positions $\kappa=1,\dots,n-1$. At each position, it first applies LLL reduction up to the end of the current block, then performs enumeration on the projected block lattice $\Lambda_{[\kappa:\kappa+d)}$, where $d=\min(\beta,n-\kappa+1)$ is the block dimension. The enumeration uses a squared radius of $r=\|\textbf{b}^*_\kappa\|^2$, and if it finds a vector shorter than $\textbf{b}^*_\kappa$, that vector is inserted at position $\kappa$. A complete pass over the basis is called a \emph{tour}, and BKZ repeats these tours until no further changes occur or a computational budget is reached.

The quality of BKZ reduction depends on the block size $\beta$. In particular, BKZ-$\beta$ is expected to produce a first basis vector of length approximately $\delta_0(\beta)^n\det(\Lambda)^{1/n}$, where $\delta_0(\beta)\approx\big(\tfrac{\beta}{2\pi e}(\pi\beta)^{1/\beta}\big)^{1/(2(\beta-1))}$ is the root-Hermite factor~\citep{chen2013reduction}. Larger block sizes generally yield stronger reduction at a higher computational cost. Concrete security estimates therefore identify the smallest block size $\beta$ sufficient to solve the target instance and estimate the corresponding cost of the SVP oracle~\citep{albrecht2015concrete}. For block sizes below the regime where sieving becomes faster, approximately 70 in the implementations considered by existing cost analyses, enumeration serves as the SVP oracle~\citep{albrecht2019general,albrecht2021lattice}.

\subsection{Policy gradients and evolution strategies}
\label{sec:background-rl}

Policy-gradient methods in reinforcement learning optimize a parameterized policy $\pi_\theta$ to maximize the expected reward obtained from its actions. Let $\pi_\theta(a)$ denote the probability distribution over actions $a$, parameterized by $\theta$, and let $r(a)$ be the reward associated with an action. The objective is to maximize the expected reward $J(\theta)=\E_{a\sim\pi_\theta}[r(a)]$. When the reward cannot be differentiated directly with respect to the policy parameters, the score-function identity provides an alternative gradient estimator:

\begin{equation}
\nabla_\theta J(\theta)
=\E_{a\sim\pi_\theta}
\left[r(a)\nabla_\theta\log\pi_\theta(a)\right].
\label{eq}
\end{equation}

This identity forms the basis of the REINFORCE algorithm~\citep{williams1992simple}, which estimates the gradient using sampled actions and their observed rewards, without requiring gradients through the environment. To reduce the variance of the estimator, an action-independent baseline $b$ can be subtracted from the reward without introducing bias. An entropy regularization term can also be added to encourage exploration and prevent the policy distribution from collapsing prematurely.

For stateless policies, where actions are sampled independently of any environment state, policy-gradient optimization is closely related to evolution strategies (ES). In particular, when $\pi_\theta$ is a Gaussian distribution over the parameters of the object being optimized, REINFORCE estimates the gradient by sampling parameter perturbations and evaluating their rewards. This is the same score-function principle underlying natural evolution strategies (NES) and parameter-exploring policy gradients~\citep{wierstra2014natural,sehnke2010parameter,salimans2017evolution}. The main distinction is that NES applies a natural-gradient update, while REINFORCE typically uses an ordinary gradient-based optimizer.

Other approaches to noisy black-box optimization include covariance matrix adaptation evolution strategies (CMA-ES)~\citep{hansen2001completely,hansen2009method} and model-based algorithm configuration~\citep{hutter2011sequential,lindauer2022smac3}. We compare our policy-gradient approach against CMA-ES and random search in Section~\ref{sec:exp-optimizers}.

\begin{algorithm}[t]
\caption{One BKZ tour as implemented in \fpylll{} with a pluggable pruned oracle}
\label{alg:bkz}
\begin{algorithmic}[1]
\Require basis $B=(\textbf{b}_1,\dots,\textbf{b}_n)$, block size $\beta$, schedule $R$
\State $B\gets\textsc{LLL}(B)$; \quad \textit{clean} $\gets$ \textbf{true}
\For{$\kappa=1$ \textbf{to} $n-1$}
  \State $d\gets\min(\beta,n-\kappa+1)$
  \State $\textsc{LLL}(\textbf{b}_1,\dots,\textbf{b}_{\kappa+d-1})$
    \Comment{pre-processing; \textit{clean} $\gets$ \textbf{false} on any swap}
  \State $\vv\gets\textsc{Enum}\big(\Lambda_{[\kappa:\kappa+d)},\ r=\|\textbf{b}^*_\kappa\|^2,\ R \text{ at dimension } d\big)$
  \If{$\|\vv\|^2<0.99\,\|\textbf{b}^*_\kappa\|^2$}
    \State insert $\vv$ at position $\kappa$; \quad \textit{clean} $\gets$ \textbf{false}
  \EndIf
  \State size-reduce $\textbf{b}_1,\dots,\textbf{b}_\kappa$
\EndFor
\State \Return $B$, \textit{clean}
\end{algorithmic}
\end{algorithm}
\section{Method}
\label{sec:method}

\subsection{Pruning as a single-step decision}
\label{sec:method-mdp}

We formulate pruning schedule selection as a stateless, single-step decision problem, where the policy selects an entire pruning schedule as a single action and receives a reward based on the resulting BKZ performance.

\textbf{Observation.} The policy receives a constant input, independent of the current lattice instance. Consequently, it learns a single distribution over pruning schedules that aims to perform well on average across instances of a fixed family and block size. Although instance-specific features, such as the Gram--Schmidt profile, could be incorporated into the policy, we leave this extension for future work.


\textbf{Action.} The action consists of a pruning schedule for a given block size $\beta$. To ensure that the resulting schedule is monotonically non-increasing, we parameterize its coefficients as
\begin{equation}
R_0=1,\qquad
R_i=R_{i-1}\,\sigma(\theta_i),
\quad i=1,\dots,\beta-1,
\end{equation}
where $\sigma$ denotes the logistic sigmoid function and $\theta\in\R^{\beta-1}$ is the vector of schedule parameters. This parameterization guarantees that every sampled action produces a valid pruning schedule. Since non-monotone bounds introduce redundant search without improving pruning effectiveness, restricting the search to monotone schedules does not exclude useful solutions. For trailing blocks with dimensions smaller than $\beta$, we adapt the schedule using log-linear interpolation over normalized depth while preserving its final coefficient. The search distribution is initialized so that its mean schedule matches one of \fplll{}'s existing pruning strategies (Section~\ref{sec:exp-test}).

\textbf{Environment step.} For each rollout, we generate a fresh lattice instance and apply an initial  LLL reduction (Section~\ref{sec:setup}). Starting from identical copies of the reduced basis, we then execute BKZ twice: once with the sampled schedule and once with a fixed reference schedule, back to back in the same process. Since the first execution in a pair tends to be slightly slower, we reverse the execution order for half of each batch. Rollouts are independent and evaluated in parallel.

\textbf{Objective.} Unlike standalone enumeration, where unsuccessful searches can be repeated on re-randomized bases until a target vector is found, BKZ may fail to reach the target within a fixed budget of $T$ tours. Therefore, optimizing runtime alone could favor overly aggressive pruning schedules that terminate quickly without solving the instance. To account for both runtime and success rate, we evaluate a strategy using its break-rate-adjusted time,
$\tilde{t}=\bar{t}/p_{\mathrm{break}}$,
where $\bar{t}$ is the average runtime and $p_{\mathrm{break}}$ is the probability of successfully breaking an instance. This quantity represents the expected time to achieve one successful break under independent repeated attempts. We compare strategies using the log-ratio
$\log\tilde{t}_{\mathrm{ref}}-\log\tilde{t}$,
so that halving the success probability incurs the same penalty as doubling the runtime.

Since each rollout provides only a single runtime and binary success indicator for each strategy, we use the following surrogate reward during training:

\begin{equation}
  r=\log t_{\mathrm{ref}}-\log t_{\mathrm{policy}}
    +\lambda\,\big(b_{\mathrm{policy}}-b_{\mathrm{ref}}\big),
  \qquad b\in\{0,1\},\ \lambda=2,
  \label{eq:reward}
\end{equation}

where $b$ indicates whether the instance was successfully broken. The success term penalizes failed attempts, with $\lambda=2$ corresponding to a time-equivalent penalty of $e^\lambda\approx7.4$ for failure. During training, if a pruned BKZ run completes a tour without modifying the basis before reaching the target, it continues using the reference schedule. This prevents the policy from exploiting premature termination to obtain artificially low runtimes. Unless otherwise stated, all evaluations in Section~\ref{sec:results} use the learned schedules independently, without this fallback mechanism. Throughout training, the reference is \fplll{}'s optimized pruning table (\auto{}).

\subsection{Policy parameterization}
\label{sec:method-policy}

Rather than learning a single pruning schedule, we learn a probability distribution over possible schedules to enable exploration during training. Specifically, we model the policy as a diagonal Gaussian distribution over the schedule parameters $\theta\in\R^{\beta-1}$ introduced in Section~\ref{sec:background-rl}:

\begin{equation}
\theta\sim\pi_\phi
=\mathcal{N}\left(\mu_\phi,\operatorname{diag}(\exp(2s_\phi))\right),
\end{equation}

where $\mu_\phi$ and $s_\phi$ represent the mean and log-standard deviation vectors, respectively, and $\phi$ denotes the learnable policy parameters. At each rollout, a parameter vector $\theta$ is sampled from this distribution and converted into a valid pruning schedule using the monotone parameterization defined earlier.

\begin{figure}[t]
    \centering
    \includegraphics[width=1.0\textwidth]{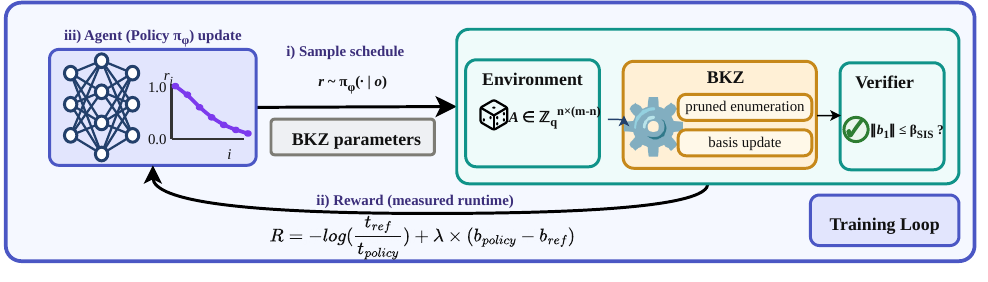}
    \caption{Our approach learns the mean and log-standard deviation of the Gaussian distribution from a measured time of end-to-end BKZ instances.}
    \label{fig:policy-parameterizations}
\end{figure}

We consider two approaches to learning this distribution, illustrated in Figure~\ref{fig:policy-parameterizations}. In the \emph{direct parameterization}, the mean and log-standard deviation are treated as independent learnable vectors, updated directly during training. In the \emph{MLP parameterization}, a neural network with three hidden layers of 64 units maps a constant input to the same two vectors. The MLP's output layer is initialized with zero weights and biases corresponding to the initial mean and log-standard deviation, ensuring that both approaches begin with the same Gaussian distribution. The initial mean is chosen so that its corresponding pruning schedule matches one of \fplll{}'s existing strategies.

Since the MLP receives a constant input, it does not introduce instance-dependent behavior or increase the expressiveness of the Gaussian policy. Instead, it changes how gradient updates affect the distribution parameters, potentially leading to different optimization dynamics under Adam (Appendix~\ref{app:sweep}). Unless otherwise stated, the experiments in Section~\ref{sec:results} use the MLP parameterization.

\subsection{Policy optimization}
\label{sec:method-reinforce}

We optimize the Gaussian policy using REINFORCE~\citep{williams1992simple}, following the policy-gradient formulation introduced in Section~\ref{sec:background-rl}. At each training iteration, we sample a batch of $B=128$ parameter vectors $\theta_i\sim\pi_\phi$, each representing a different pruning schedule. The schedules are evaluated in parallel across multiple worker processes, with each worker running BKZ on a fresh instance using both the sampled schedule and the reference configuration. The resulting rewards $r_i$ are computed according to Equation~\ref{eq:reward}.

To improve training stability, we normalize the rewards within each batch. Specifically, we subtract the batch mean $\bar r$ as a baseline and divide by the batch standard deviation $s_r$, obtaining the normalized advantages $A_i=(r_i-\bar r)/s_r$. We then minimize the following policy-gradient loss:

\begin{equation}
\label{eq:policy_loss}
\mathcal{L}(\phi)
=
-\frac{1}{B}\sum_{i=1}^{B}
A_i\log\pi_\phi(\theta_i)
-\eta\,\mathcal{H}(\pi_\phi),
\end{equation}

where $\mathcal{H}(\pi_\phi)$ denotes the entropy of the Gaussian policy and $\eta=10^{-3}$ is the entropy regularization coefficient. The first term encourages the policy to assign higher probabilities to schedules with above-average rewards, while the entropy term promotes exploration by discouraging the distribution from collapsing prematurely.

We optimize this objective using Adam with gradient clipping and a cosine-decaying learning rate. The complete training procedure is summarized in Algorithm~\ref{alg:reinforce}, with additional implementation details and hyper-parameters provided in Appendix~\ref{app:hyper}.

\begin{algorithm}[t]
\caption{Parallel policy-gradient optimization of pruning schedules}
\label{alg:reinforce}
\begin{algorithmic}[1]
\Require Gaussian policy $\pi_\phi$, batch size $B$, training iterations $T$, entropy coefficient $\eta$, learning-rate schedule

\For{$t=1,\dots,T$}
    \State Sample $\theta_1,\dots,\theta_B\sim\pi_\phi$

    \ForAll{$i=1,\dots,B$ \textbf{in parallel}}
        \State Generate and LLL-reduce a fresh lattice instance
        \State Run BKZ with the sampled schedule $R(\theta_i)$
        \State Run BKZ with the reference schedule
        \State Compute reward $r_i$ using Eq.~\ref{eq:reward}
    \EndFor

    \State Compute batch mean $\bar r$ and standard deviation $s_r$
    \State $A_i\gets(r_i-\bar r)/s_r$ for all $i$
    \State $\mathcal{L}\gets-\frac{1}{B}\sum_{i=1}^{B}
    A_i\log\pi_\phi(\theta_i)-\eta\,\mathcal{H}(\pi_\phi)$
    \State Compute and clip $\nabla_\phi\mathcal{L}$
    \State Update $\phi$ using Adam
    \State Update the learning rate
\EndFor
\end{algorithmic}
\end{algorithm}

\section{Experimental setup}
\label{sec:setup}

\textbf{Instances.} We evaluate our method on instances of the Short Integer Solution (SIS) problem. Each instance is defined by a uniformly sampled matrix $A\in\Z_q^{n\times(m-n)}$, where $q$ is the modulus and $m$ is the lattice dimension. The objective is to find a non-zero integer vector $\vx\in\Z^m$ satisfying
\begin{equation}
\|\vx\|\le\beta_{\mathrm{SIS}},
\qquad
[\,I_n\mid -A\,]\,\vx\equiv\mathbf{0}\pmod q,
\end{equation}
where $\beta_{\mathrm{SIS}}$ denotes the target norm bound. Equivalently, solving SIS corresponds to finding a sufficiently short vector in the $q$-ary lattice
$\Lambda=\Lambda_q^\perp([\,I_n\mid -A\,])$,
which has dimension $m$ and determinant $q^n$.

We construct a basis for this lattice from the rows of
\begin{equation}
B =
\begin{bmatrix}
qI_n & 0 \\
A^\top & I_{m-n}
\end{bmatrix}.
\end{equation}
Each basis is first reduced using LLL before applying BKZ. We consider an instance successfully broken when BKZ produces a first basis vector satisfying
$\|\textbf{b}_1\|\le\beta_{\mathrm{SIS}}$.

Table~\ref{tab:presets} summarizes the three SIS instance families used in our experiments. We characterize their difficulty using two quantities. The first is the \emph{slack} $\gamma=\beta_{\mathrm{SIS}}/\mathrm{gh}(\Lambda)$, which measures the target norm relative to the Gaussian heuristic. The second is the required root-Hermite factor,
\begin{equation}
\delta_{\mathrm{req}}
=
\left(\frac{\beta_{\mathrm{SIS}}}{q^{n/m}}\right)^{1/m},
\end{equation}
which describes the reduction quality needed to reach the target. Specifically, substituting $\delta_{\mathrm{req}}$ into the BKZ output estimate $\delta^m\det(\Lambda)^{1/m}$ from Section~\ref{sec:background-bkz} gives the target norm $\beta_{\mathrm{SIS}}$. We choose the modulus $q$ sufficiently large so that the LLL-reduced bases do not contain initial or trailing runs of Gram--Schmidt norms equal to $q$ or $1$, respectively, ensuring that BKZ has meaningful reduction work throughout the basis.

These randomly generated $q$-ary SIS instances provide controlled workloads for evaluating classical, enumeration-based BKZ. They are not intended to reproduce the structured module-lattice distributions or security parameters of standardized ML-KEM and ML-DSA.

\begin{table}[t]
\caption{Parameters of the three SIS instance families. The corresponding lattices have dimension $m$ and determinant $q^n$. The target norm is denoted by $\beta_{\mathrm{SIS}}$, while $\gamma$ measures its ratio to the Gaussian heuristic and $\delta_{\mathrm{req}}$ is the root-Hermite factor required to reach it.}
\label{tab:presets}
\begin{center}\small
\begin{tabular}{lrrrrrrr}
\toprule
family & $n$ & $q$ & $m$ & $\beta_{\mathrm{SIS}}$ & $\mathrm{gh}(\Lambda)$ & $\gamma$ & $\delta_{\mathrm{req}}$\\
\midrule
\textsc{medium} & 40 & 127 &  80 &  42 & 24.4 & 1.72 & 1.0166\\
\textsc{hard}   & 50 & 251 & 100 &  62 & 38.3 & 1.62 & 1.0137\\
\textsc{xl}     & 60 & 509 & 120 & 111 & 59.8 & 1.86 & 1.0134\\
\bottomrule
\end{tabular}
\end{center}
\end{table}

\textbf{BKZ protocol.} We use the BKZ implementation in \fpylll~\citep{fpylll} (\fplll version 5.4.5) with default flags, replacing its SVP oracle with pruned enumeration using a squared radius of $r=\|\mathbf{v}^*_{\kappa}\|^2$. Since this radius always includes at least one lattice vector ($\mathbf{v}_{\kappa}$), unpruned enumeration is guaranteed to find a solution. Pruned enumeration returns the shortest vector within the remaining search tree, which may be $\mathbf{v}_{\kappa}$ itself, in which case the block remains unchanged. Although our implementation supports re-randomizing the block and retrying when enumeration returns no vector, this does not occur with the chosen radius. Thus, each oracle call consists of a single pruned enumeration. BKZ continues until the instance is successfully broken, a tour produces no changes, or a maximum of $50$ tours is reached. Runs that terminate without reaching the target norm are considered unsuccessful.

\textbf{Baselines.} We compare our learned schedules against the three pruning strategies provided by \fplll{} (Section~\ref{sec:background-pruning}): no pruning (\none{}), linear pruning (\linear{}), and optimized pruning (\auto{}). Each strategy is evaluated across a range of block sizes, and its fastest configuration is selected independently. This ensures that improvements are measured against the best available baseline rather than against a fixed block size.

\textbf{Validation and test.} We use separate validation and test instances to avoid selecting configurations based on test performance. All experimental choices are made using validation instances, including the baseline grid search (30 instances per configuration), learning-rate selection, choice of training settings, and selection between the final and best-scoring checkpoints (50 instances per checkpoint evaluation). Final performance is measured on a separate test stream containing 500 instances for \textsc{medium} and 300 instances each for \textsc{hard} and \textsc{xl}. To ensure fair comparisons, all strategies within an experimental setting are evaluated on the same test instances, including baselines evaluated at their individually selected block sizes. We also rotate the execution order across instances to reduce systematic timing bias. Training instances are generated from independent random streams for each worker.

\textbf{Timing.} We measure the wall-clock runtime of BKZ, starting from the first tour and ending when the target norm is reached or the run terminates. Instance generation and the initial LLL reduction are excluded from these measurements. We also exclude the computation of pruning coefficients (table lookup for \auto{} and schedule decoding for learned policies) and enumeration node counting, since deployed schedules use fixed coefficients and node counting is only required for instrumentation. Together, these operations account for less than 0.5\% of the runtime for linear and learned schedules, and 1--4\% for \auto{} (Section~\ref{sec:exp-anatomy}). All evaluations are single-threaded, with each process pinned to a dedicated physical core on one socket of a dual-socket Intel Xeon Gold 6338 system (24 processes). Test evaluations are conducted on an otherwise idle machine, and process CPU time agrees with wall-clock time within 0.5\% per run. We observe that the first strategy evaluated on an instance can be up to 8\% slower than subsequent strategies. To mitigate this effect, we rotate the evaluation order across instances so that the resulting bias is distributed evenly among strategies.

\textbf{Statistics.} We report speedups as ratios of break-rate-adjusted runtimes (Section~\ref{sec:method-mdp}), with 95\% confidence intervals obtained using paired bootstrap resampling over instances ($10^4$ resamples). For statistical significance, we apply Holm correction to the $p$-values of comparisons against the best baseline configuration selected on validation instances. All corrected $p$-values are below $0.003$, except for the \textsc{hard}/30 setting reported in the appendix, where the learned schedule performs comparably to the best baseline ($p=1$). We additionally report enumeration node counts as a hardware-independent measure of computational effort.

\section{Results}
\label{sec:results}

We evaluate our approach through six questions. First, we identify the fastest \fplll{} configuration for each instance family (Section~\ref{sec:exp-grid}) and analyze how BKZ spends its runtime (Section~\ref{sec:exp-anatomy}). We then measure the performance of learned pruning schedules on unseen test instances (Section~\ref{sec:exp-test}) and investigate whether their improvements extend to other BKZ implementations (Section~\ref{sec:exp-native}). Finally, we compare different optimization methods (Section~\ref{sec:exp-optimizers}) and examine the transferability of learned schedules and the computational cost of training (Section~\ref{sec:exp-transfer}). All training hyper-parameters were selected using validation instances, including a learning-rate sweep described in Appendix~\ref{app:sweep}.

\subsection{Baseline}
\label{sec:exp-grid}
The performance of BKZ depends on both the pruning strategy and the block size. Therefore, comparing a learned schedule against a baseline at the same block size may over-state its improvement, since the baseline could perform better at a different block size. To ensure a fair comparison, we evaluate all three \fplll{} pruning strategies across block sizes from 20 to 50 on validation instances, restricting unpruned BKZ to block sizes where individual runs remain computationally feasible. We additionally evaluate linear pruning at $\beta=55$ on \textsc{hard} and \textsc{xl}. For each family, we select the fastest configuration across both pruning strategies and block sizes.

\begin{figure}[t]
\begin{center}
\includegraphics[width=0.9\textwidth]{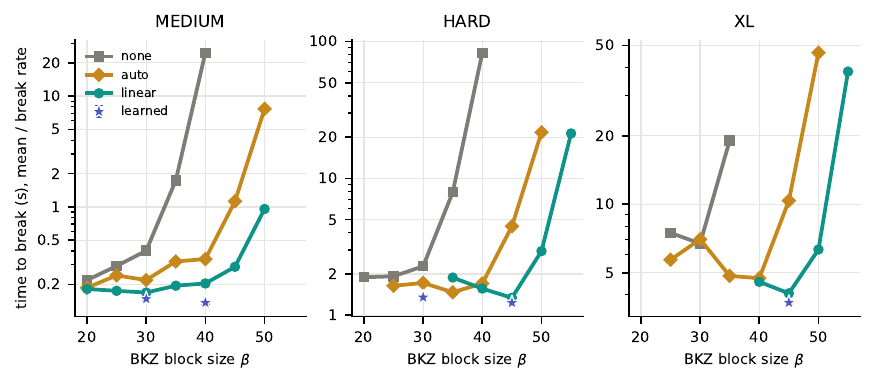}
\end{center}
\caption{Break-rate-adjusted runtime as a function of BKZ block size for the three \fplll{} pruning strategies on validation instances (logarithmic scale). Configurations with break rates below 0.9 are omitted. Stars indicate learned schedules evaluated on the same validation instances, with markers showing the mean over three training seeds and error bars indicating their range (Section~\ref{sec:exp-test}).}
\label{fig:grid}
\end{figure}

\begin{table}[h]
\caption{Best block size and corresponding time to break (s) for each \fplll{} pruning strategy on validation instances, with bootstrap confidence intervals. The final column reports the ratio between the fastest unpruned and pruned configurations. Linear pruning achieves the lowest runtime on all three families and serves as the baseline in Table~\ref{tab:test}.}
\label{tab:envelope}
\begin{center}\footnotesize
\setlength{\tabcolsep}{4pt}
\begin{tabular}{lrrrr}
\toprule
family & \linear{} & \auto{} & \none{} & \none{} / pruned\\
\midrule
\textsc{medium} & $\beta{=}30$: 0.169 [0.157,\,0.181] & $\beta{=}20$: 0.187 [0.165,\,0.209] & $\beta{=}20$: 0.218 [0.200,\,0.237] & 1.29\\
\textsc{hard}   & $\beta{=}45$: 1.34 [1.27,\,1.42]    & $\beta{=}35$: 1.47 [1.39,\,1.56]    & $\beta{=}20$: 1.90 [1.73,\,2.07]    & 1.41\\
\textsc{xl}     & $\beta{=}45$: 4.06 [3.82,\,4.29]    & $\beta{=}40$: 4.73 [4.51,\,4.95]    & $\beta{=}30$: 6.72 [6.27,\,7.20]    & 1.66\\
\bottomrule
\end{tabular}
\end{center}
\end{table}

As shown in Figure~\ref{fig:grid} and Table~\ref{tab:envelope}, linear pruning achieves the lowest runtime among the evaluated configurations on all three families, with the best block size of $\beta=30$ for \textsc{medium} and $\beta=45$ for \textsc{hard} and \textsc{xl}. On the two larger families, runtime increases sharply beyond $\beta=45$, while smaller block sizes may fail to reach the target reliably. This
highlights the importance of selecting the pruning strategy and block size jointly.

The numerically optimized pruning table (\auto{}) is not the fastest option on any of the three families. Although its coefficients are designed to minimize the expected enumeration cost at a fixed probability of finding the shortest vector, this objective does not necessarily minimize the overall runtime of BKZ. At larger block sizes, optimized pruning explores substantially more enumeration nodes without a corresponding improvement in reduction efficiency (Section~\ref{sec:exp-anatomy}). Overall, the best pruned configurations are $1.29$, $1.41$, and $1.66$ times faster than the best unpruned configurations on \textsc{medium}, \textsc{hard}, and \textsc{xl}, respectively.

\subsection{Understanding BKZ Runtime}
\label{sec:exp-anatomy}
\begin{figure}[h]
\begin{center}
\includegraphics[width=\textwidth]{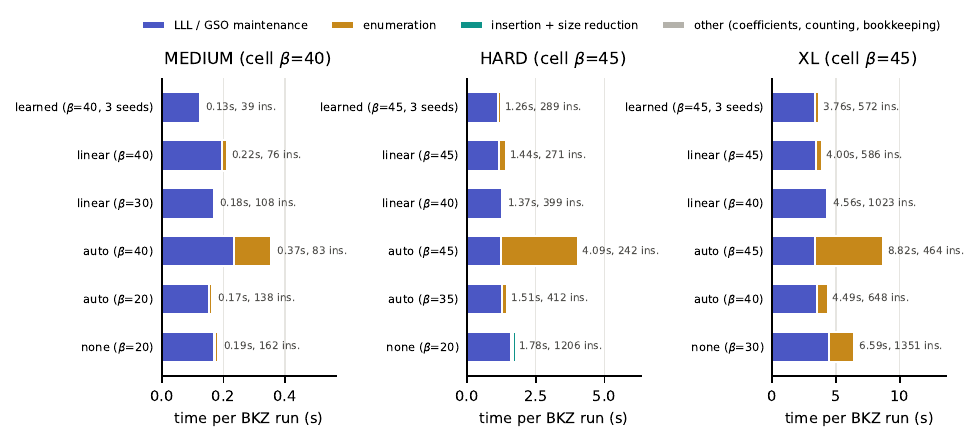}
\end{center}
\caption{Breakdown of mean BKZ runtime by computational stage on the test instances. We compare the learned schedules (pooled across three training seeds) with \fplll{}'s pruning strategies, evaluated both at the learned schedule's block size and at their individually selected best block sizes. Labels indicate the total runtime and the average number of inserted vectors per run.}
\label{fig:breakdown}
\end{figure}

To understand BKZ's runtime, we measure the time spent in each stage of the algorithm (Figure~\ref{fig:breakdown}). These stages include LLL reduction at the beginning of each tour and before each SVP call, enumeration, vector insertion and subsequent size reduction, computation of pruning coefficients, node counting, and other bookkeeping operations. Under the best-performing schedules, including \linear{} and the learned schedules, enumeration accounts for only 3--17\% of the total runtime, while LLL reduction and the associated Gram--Schmidt maintenance dominate at 80--94\%. Vector insertion and size reduction account for another 2--4\%, while coefficient computation and node counting contribute less than 0.5\%. For \auto{}, these auxiliary operations account for 1--4\%, as its table lookup requires computing the Gaussian heuristic for each block. At larger block sizes, \auto{} also spends substantially more time in enumeration, reaching 32\% at $\beta=40$ on \textsc{medium} and 60--68\% at $\beta=45$. This helps explain its poor performance in these settings.

We fit linear models to the measured runtimes on the test instances to better understand these costs. Enumeration time scales approximately linearly with the number of visited nodes, at $35$--$38$\,ns per node plus an overhead of about $20\,\mu$s per call ($R^2\ge0.95$ across all settings). For a given learned or linear schedule, LLL reduction and Gram--Schmidt maintenance can similarly be modeled as a fixed cost per run plus $1.2$--$4.4$\,ms per inserted vector, explaining 68--99\% of the observed runtime variance. This relationship arises because inserting a vector modifies the basis, requiring subsequent LLL operations to restore its reduction through integer basis updates and recomputation of the affected Gram--Schmidt coefficients. Consequently, the overall runtime of BKZ depends on three interacting factors: the number of enumeration nodes, the number of vector insertions, and the number of tours required to reach the target. Traditional enumeration cost models primarily account for the first.

Our learned schedules exploit these trade-offs differently across instance families. On \textsc{medium} at $\beta=40$, the learned schedules visit 1.5--2.3 times more enumeration nodes than the fastest \fplll{} configuration, \linear{} at $\beta=30$ (up to 4 times more with other initializations), yet achieve a $1.28$ times speedup. This improvement is primarily associated with fewer vector insertions: the learned schedules insert approximately 40 vectors across 170 SVP calls, compared with 108 insertions across 181 calls for \linear{} at $\beta=30$, and 76 across 111 calls at $\beta=40$. Thus, ranking schedules by enumeration nodes alone would favor the slower configurations. On \textsc{hard} at $\beta=45$, the improvement instead comes primarily from enumeration efficiency. The learned schedules explore approximately three times fewer nodes than \linear{}, reducing the share of runtime spent in enumeration from 17\% to 7--8\%, despite slightly more insertions. On \textsc{xl}, where enumeration already accounts for only 12\% of the runtime under \linear{} at $\beta=45$, there is less opportunity for improvement through reducing enumeration cost alone.

\subsection{Performance of Learned Pruning Schedules}
\label{sec:exp-test}
We train the learner separately for each instance family, using $\beta=45$ for \textsc{hard} and \textsc{xl}, corresponding to their fastest \fplll{} configurations, and $\beta=40$ for \textsc{medium}. Each learner is initialized from \linear{} and uses \fplll{}'s optimized pruning table (\auto{}) as the reference and fallback during training. We train three independent seeds for 1000 epochs each, and evaluate the resulting schedules on unseen test instances without the fallback mechanism.

\begin{table}[h]
\caption{Performance of learned pruning schedules compared with the fastest \fplll{} configuration selected on validation instances (Table~\ref{tab:envelope}). Results are reported on 500 test instances for \textsc{medium} and 300 for each larger family. Times are break-rate-adjusted (s), and speedups are averaged over three training seeds. Brackets indicate the lowest lower bound and highest upper bound across the seeds' 95\% paired bootstrap confidence intervals. Additional per-seed results, comparisons with the fastest configurations observed on test instances, and results for two additional training settings are provided in Appendix~\ref{app:test}.}

\label{tab:test}
\begin{center}\small
\begin{tabular}{lrlrrrrl}
\toprule
 & & \multicolumn{2}{c}{Fastest conventional \fplll{} configuration} & \multicolumn{3}{c}{learned schedule} & \\
\cmidrule(lr){3-4}\cmidrule(lr){5-7}
family & dim. & option & time & $\beta$ & time & break & speedup\\
\midrule
\textsc{medium} & 80 & \linear{} ($\beta{=}30$) & 0.178 & 40 & 0.139 & 0.96 & \textbf{1.28} [1.22, 1.34] \\
\textsc{hard} & 100 & \linear{} ($\beta{=}45$) & 1.44 & 45 & 1.26 & 1.00 & \textbf{1.14} [1.10, 1.19] \\
\textsc{xl} & 120 & \linear{} ($\beta{=}45$) & 3.99 & 45 & 3.76 & 1.00 & \textbf{1.06} [1.03, 1.10] \\
 
\bottomrule
\end{tabular}
\end{center}
\end{table}

As shown in Table~\ref{tab:test}, the learned schedules outperform the fastest \fplll{} configurations across all three instance families, achieving average speedups of $1.28$, $1.14$, and $1.06$ on \textsc{medium}, \textsc{hard}, and \textsc{xl}, respectively. The improvements are consistent across all training seeds, with every 95\% confidence interval remaining above 1. Furthermore, the learned schedules successfully break 96--100\% of the test instances without relying on the reference fallback.

\begin{figure}[h]
\begin{center}
\includegraphics[width=\textwidth]{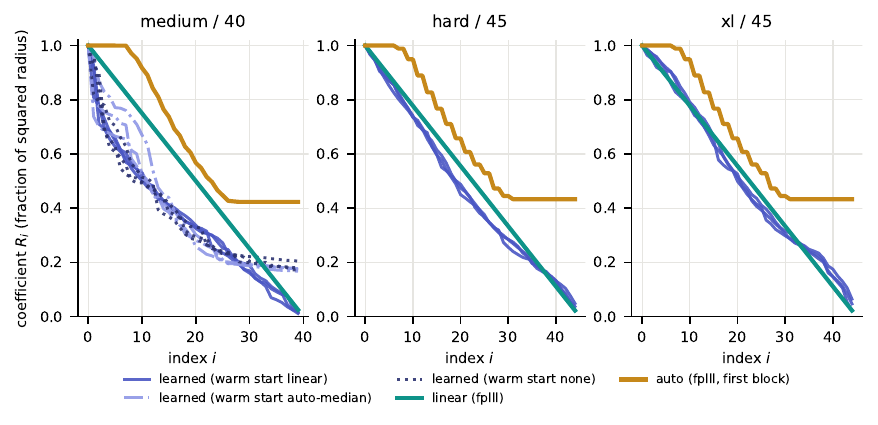}
\end{center}
\caption{Learned pruning schedules compared with \fplll{}'s standard strategies. Coefficients follow \fplll{}'s convention, where index $i$ corresponds to $\beta-i$ fixed coordinates. Three training seeds are shown for each setting, including all three initializations on \textsc{medium}. The \auto{} schedule corresponds to the first block of the first instance.}
\label{fig:schedules}
\end{figure}

\textbf{Robustness to configuration and initialization.} We further examine whether these improvements depend on the choice of baseline, initialization, or training block size. Even when comparing against the fastest baseline configuration observed on the test instances themselves, the learned schedules remain $1.21$ times faster on \textsc{medium} and $1.09$ times faster on \textsc{hard}. These baselines differ from those selected during validation: \auto{} at $\beta=20$ for \textsc{medium} and \linear{} at $\beta=40$ for \textsc{hard}. On \textsc{medium}, we also train from two additional initializations: the median schedule from \auto{}'s table and no pruning (\none{}). Across all three initializations and three seeds each, the resulting nine schedules achieve performance within 15\% of one another and exhibit similar shapes (Figure~\ref{fig:schedules}). Training at $\beta=30$, where \linear{} achieves its best performance, also yields a speedup of $1.22$. These comparisons highlight the importance of baseline selection: at the learned schedule's block size alone, the improvement on \textsc{medium} would appear to be $1.6$ times over \linear{} and $2.6$ times over \auto{}, substantially larger than the improvement over the best configuration selected across block sizes.

\begin{figure}[h]
\begin{center}
\includegraphics[width=0.8\textwidth]{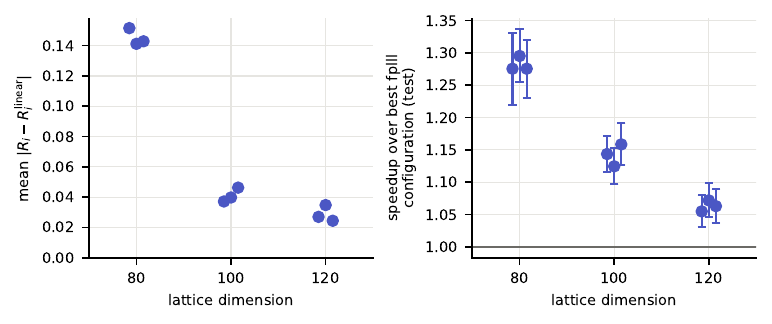}
\end{center}
\caption{Similarity to linear pruning and performance of learned schedules across the three instance families. Left: mean absolute difference between learned and linear pruning coefficients. Right: speedup over the fastest \fplll{} configuration selected on validation instances, measured on the test stream with 95\% paired bootstrap confidence intervals. Each point corresponds to one training seed initialized from \linear{}.}
\label{fig:trend}
\end{figure}

\textbf{Similarity to linear pruning.} Figure~\ref{fig:trend} compares the learned schedules with \linear{} in terms of their mean absolute coefficient differences and corresponding speedups. On \textsc{medium}, the learned schedules differ from \linear{} by $0.15$ on average per coefficient, compared with only $0.04$ on \textsc{hard} and $0.03$ on \textsc{xl}. The corresponding speedups over the fastest conventional \fplll{} configuration are $1.28$, $1.14$, and $1.06$, respectively. Even when trained at $\beta=30$, where \linear{} itself performs best, the learned schedules on \textsc{medium} maintain an average coefficient difference of $0.08$, indicating that their deviation is not solely due to the larger training block size.

Figure~\ref{fig:schedules} further illustrates these differences. On \textsc{medium}, the learned schedules generally impose tighter bounds than \linear{} near the bottom of the enumeration tree, where more coordinates are fixed, while some allow looser bounds near the top. Despite differences in their coefficients, schedules obtained from different initializations achieve similar runtimes, primarily by reducing the number of vector insertions (Section~\ref{sec:exp-anatomy}). On \textsc{hard} and \textsc{xl}, the learned schedules closely follow \linear{}, with relatively small deviations across most coefficients. In contrast, \fplll{}'s numerically optimized table differs substantially from both and is $2.3$--$3.2$ times slower than the learned schedules at the same block size.

These observations do not necessarily indicate that linear pruning is close to optimal on larger lattices. All training runs on \textsc{hard} and \textsc{xl} at $\beta=45$ were initialized from \linear{}, potentially limiting how far the search moves from its initial schedule. An additional experiment on \textsc{hard} at $\beta=30$, initialized from the median of \auto{}'s table, achieved performance comparable to its initialization (Appendix~\ref{app:test}). Moreover, the three families differ not only in lattice dimension but also in $n$, $q$, $\gamma$, and block size. Therefore, the observed differences cannot be attributed to lattice dimension alone.

\textbf{Sensitivity analysis.} We evaluate the robustness of our results to timing instrumentation, checkpoint selection, and LLL pre-processing. Excluding pruning coefficient computation and enumeration node counting changes the reported speedups by less than 1\%. Selecting between the final checkpoint and the best-performing checkpoint on validation instances also has little effect on performance (Appendix~\ref{app:ckpt}). Finally, we repeat the experiments using \fplll{}'s \texttt{BOUNDED\_LLL} flag, which restricts LLL pre-processing before each SVP call to the current block. Basis maintenance continues to dominate runtime, accounting for 79--90\% of the total, while the learned schedules retain average speedups of $1.25$, $1.18$, and $1.03$ on \textsc{medium}, \textsc{hard}, and \textsc{xl}, respectively, measured on validation instances.


\subsection{Learned Pruning Across BKZ Implementations}
\label{sec:exp-native}
Our results so far are based on \fpylll{}'s BKZ implementation, which uses a Python tour around \fplll{}'s C++ LLL and enumeration routines. To evaluate whether the improvements extend beyond this implementation and the standard BKZ tour, which calls the SVP oracle on every block, we conduct two additional experiments on \textsc{medium} (Table~\ref{tab:beyond}). First, we apply the learned schedules directly to \fplll{}'s native C++ BKZ implementation without re-training, achieving a $1.17$ times speedup over its best configuration. Second, we integrate learned pruning into the BKZ variant of \citet{zhao2023practical}, which reduces the number of SVP calls by skipping blocks. After retraining within this modified tour, the learned schedules achieve a $1.12$ times speedup over its best \fplll{} pruning configuration and a $2.98$ times speedup over the unpruned variant as originally published. These results demonstrate that learned pruning can both transfer across implementations and complement improvements to the BKZ algorithm itself.

\begin{table}[t]
\caption{Performance of learned pruning on \textsc{medium} across two BKZ implementations, evaluated on 500 test instances. Top: \fplll{}'s native C++ BKZ, using schedules transferred without retraining. Bottom: the BKZ variant of \citet{zhao2023practical}, using schedules retrained for its modified tour with jump size $s$. Baseline configurations are selected independently on validation instances across block sizes and, where applicable, jump sizes. The unpruned variant corresponds to the originally published approach. Times are break-rate-adjusted (s), and speedups are averaged over three training seeds, with confidence interval bounds reported as in Table~\ref{tab:test}.}
\label{tab:beyond}
\begin{center}\small
\begin{tabular}{lrrrrl}
\toprule
configuration & $\beta$ & $s$ & time (s) & break & learned speedup\\
\midrule
\multicolumn{6}{l}{\emph{\fplll's native BKZ tour}}\\
learned (3 seeds) & 40 & -- & 0.132--0.134 & 0.91--0.97 & -- \\
\linear{} (best, validation) & 25 & -- & 0.157 & 1.00 & \textbf{1.17} [1.11, 1.23] \\
\auto{} & 20 & -- & 0.162 & 1.00 & 1.21 [1.15, 1.26] \\
\none{} & 20 & -- & 0.184 & 1.00 & 1.38 [1.31, 1.44] \\
\auto{}, GH radius & 35 & -- & 0.215 & 1.00 & 1.61 [1.53, 1.68] \\
 
\midrule
\multicolumn{6}{l}{\emph{tour of \citet{zhao2023practical}}}\\
learned (3 seeds) & 45 & 40 & 0.028--0.029 & 1.00 & -- \\
\none{} (as published) & 25 & 16 & 0.086 & 0.99 & \textbf{2.98} [2.79, 3.20] \\
\linear{} (best, validation) & 45 & 40 & 0.032 & 1.00 & \textbf{1.12} [1.07, 1.17] \\
\auto{}, GH radius & 40 & 32 & 0.052 & 0.90 & 1.80 [1.70, 1.92] \\
\auto{} & 40 & 32 & 0.054 & 1.00 & 1.89 [1.79, 2.00] \\
 
\bottomrule
\end{tabular}
\end{center}
\end{table}

\textbf{Native BKZ.} We evaluate the learned schedules using \fplll{}'s native C++ BKZ implementation, invoking it once per tour with the same stopping criteria and default parameters. Each pruning schedule is passed directly as a strategy object, without retraining. With \fplll{}'s default strategy table, which does not use recursive pre-processing below block size 50, this corresponds to its standard BKZ~2.0 implementation. We also evaluate the optimized pruning table with \fplll{}'s Gaussian-heuristic radius bound. For each pruning strategy, we independently select the best block size using 100 validation instances.

The native implementation runs all configurations evaluated in both implementations approximately 3.5--4\% faster than the Python tour, while visiting nearly the same number of enumeration nodes (within 2\%). This suggests that the native implementation primarily reduces implementation overhead without substantially changing the computational trade-offs identified in Section~\ref{sec:exp-anatomy}. The learned schedules achieve a $1.17$ times speedup over the best native configuration, compared with $1.28$ in the Python tour. This difference is mainly due to the stronger baseline selected during native validation: \linear{} at $\beta=25$, rather than $\beta=30$. When compared against the same \auto{} configuration at $\beta=20$, the learned schedules achieve a $1.21$ times speedup in both implementations. They successfully break 91--97\% of the test instances, slightly fewer than in the Python tour, which uses a larger enumeration radius than \fplll{}'s native default of $0.99\,\|\textbf{v}^*_\kappa\|^2$.

\textbf{A BKZ variant.} We further evaluate learned pruning in the BKZ variant proposed by \citet{zhao2023practical}, which modifies how the algorithm traverses the basis. Instead of advancing from position $\kappa$ to $\kappa+1$ after each SVP call, the algorithm advances by a jump size $s$, reducing the number of SVP calls per tour by approximately a factor of $s$. To compensate for the skipped positions, the block size is increased to $d+s-1$ for a target block size $d$; we denote this enlarged block size by $\beta$. Their analysis assumes an oracle that produces blocks close to HKZ-reduced and does not consider pruning.

We implement the jumping mechanism using \fplll{}'s C++ SVP reduction routine, focusing on the setting of one to three tours relevant to our experiments. For each pruning strategy, we jointly select the block size $\beta$ and jump size $s$ on validation instances. The unpruned configuration corresponding to the published variant performs best at $\beta=25$ and $s=16$.

Unlike the native BKZ implementation, the modified tour requires retraining. When directly transferred to the variant at $\beta=45$ and $s=40$, schedules learned in the standard BKZ tour fail to reach the target on 65--77\% of validation instances. We therefore train three new schedules within the modified tour, using its fastest \linear{} configuration ($\beta=45$, $s=40$) as initialization and \auto{} at the same parameters as the reference and fallback. The training procedure otherwise follows Section~\ref{sec:exp-test}.

As shown in Table~\ref{tab:beyond}, pruning substantially improves the performance of the modified BKZ tour. Linear pruning alone makes the originally published unpruned variant $2.66$ times faster, while the learned schedules provide an additional $1.12$ times speedup, with all training seeds achieving 95\% confidence intervals above 1. The resulting configuration successfully breaks every test instance and is $2.98$ times faster than the published unpruned variant, and $5.5$ times faster than the best configuration of the standard \fplll{} tour. The learned schedules remain close to \linear{}, with mean absolute coefficient differences of $0.02$--$0.03$, but explore approximately $1.6$ times fewer enumeration nodes. Their $1.12$ times improvement over the best pruning baseline is comparable to the $1.17$ times improvement achieved in native BKZ, indicating that much of the benefit of learned pruning is preserved even when the tour eliminates most SVP calls.

These experiments focus on \textsc{medium}, since the jumping mechanism is less effective on the two larger families when using enumeration as the SVP oracle. Unlike an oracle that fully reduces each block, enumeration inserts at most one vector per call, leaving skipped positions potentially unreduced. On 30 validation instances, jump sizes of $s\ge16$ successfully broke at most 13\% of instances on \textsc{hard} and \textsc{xl}. The best jumping configuration on \textsc{hard} achieved only a $1.09$ times speedup over \linear{} at $\beta=45$ in the standard \fplll{} tour, while no jumping configuration improved performance on \textsc{xl}.


\subsection{Comparison of Black-Box Optimizers}
\label{sec:exp-optimizers}
Although we use REINFORCE to optimize pruning schedules, other black-box optimization methods could also be applied to this problem. To evaluate the effectiveness of our approach, we compare REINFORCE against covariance matrix adaptation evolution strategies (CMA-ES) and random search. We focus on \textsc{medium} at $\beta=40$, where the learned schedules exhibit the largest deviations from \linear{}. All methods are initialized from \linear{}, use \auto{} as the reference and fallback during training, and receive the same computational budget of 1000 iterations with 128 roll-outs each, corresponding to 256{,}000 BKZ executions. Each method is evaluated using three independent seeds.

We consider four optimization configurations: (1) REINFORCE with the MLP parameterization introduced in Section~\ref{sec:method-policy}, using a learning rate of $10^{-3}$; (2) REINFORCE with the direct parameterization, using a learning rate of $3\cdot10^{-2}$ (Appendix~\ref{app:sweep}); (3) CMA-ES operating over the same schedule parameters $\theta$, with 16 candidate schedules per iteration, each evaluated over 8 rollouts, and an initial step size of $0.22$, matching the initial standard deviation of the Gaussian policies; and (4) random search, which samples 16 candidates per iteration from the initial Gaussian distribution around \linear{}. For random search, we retain the best-performing candidates and re-evaluate the top five on validation instances to reduce the effect of noisy reward estimates. Checkpoints are selected using validation instances, following Section~\ref{sec:exp-test}, and all methods are evaluated on the same 500 test instances.

\begin{figure}[t]
\begin{center}
\includegraphics[width=\textwidth]{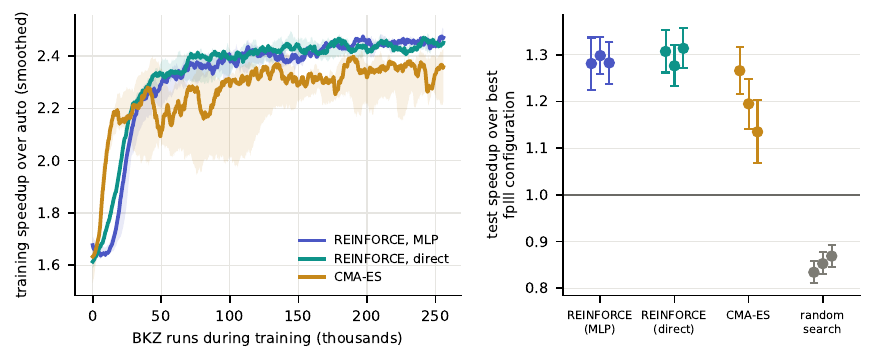}
\end{center}
\caption{Comparison of black-box optimizers under equal training budgets on \textsc{medium} at $\beta=40$. Left: geometric-mean speedup over \auto{} for schedules sampled during training, smoothed using an exponential moving average. Lines indicate the median and shaded regions show the range across three training seeds. Random search is omitted from this panel because it continues sampling around the initial distribution. Right: speedup over the fastest \fplll{} configuration on the test instances, with one point per seed and 95\% paired bootstrap confidence intervals.}
\label{fig:optimizers}
\end{figure}

As shown in Figure~\ref{fig:optimizers}, both REINFORCE parameterizations achieve consistent improvements over the fastest \fplll{} configuration, with speedups of $1.28$--$1.31$ and all 95\% confidence intervals above $1.23$. Their success rates range from 93--98\% across test instances. CMA-ES improves more rapidly during the first 20{,}000 BKZ executions but converges to weaker and less consistent solutions, with speedups ranging from $1.13$ to $1.27$ across seeds. One CMA-ES run also achieves a lower break rate of 82\%. Random search, in contrast, fails to improve upon its initialization within the same computational budget. Its best candidates require approximately $0.20$--$0.21$\,s, comparable to \linear{} at $\beta=40$, and achieve only $0.83$--$0.87$ times the performance of the fastest \fplll{} configuration. This suggests that, in the 39-dimensional parameter space, randomly sampled schedules rarely provide improvements large enough to distinguish from the noise in the reward estimates.

\textbf{Computational overhead.} The optimization algorithms themselves contribute a negligible fraction of the total training cost at the dimensions considered. An optimization iteration requires only $0.6$--$4.3$\,ms, compared with $5.6$--$5.8$\,s for the corresponding BKZ evaluations, accounting for at most $0.08\%$ of training time. To examine how this overhead scales with the number of schedule parameters, we also measure optimizer execution time independently of BKZ. For CMA-ES with 16 candidates, iteration time increases from $1.2$\,ms at dimension 29 to $6$\,ms at dimension 100, $38$\,ms at dimension 200, and $148$\,ms at dimension 400. In comparison, REINFORCE updates require approximately $3$--$5$\,ms over the measured dimensions. Thus, while the computational cost of CMA-ES grows more rapidly with dimensionality, this overhead is negligible for the block sizes considered in our experiments.

\textbf{Performance on larger instances.} We additionally compare REINFORCE and CMA-ES on \textsc{hard} at $\beta=45$, where the learned schedules remain close to \linear{}. In this setting, CMA-ES is competitive with REINFORCE. Using half the training budget (500 iterations and two seeds), CMA-ES achieves speedups of $1.09$--$1.14$ over the fastest conventional \fplll{} configuration, compared with $1.12$--$1.16$ for the MLP-based REINFORCE learner after 1000 iterations. At matched numbers of BKZ executions, their training curves also overlap, achieving approximately $3.0$--$3.2$ times speedup over \auto{} after 100, 250, and 500 iterations. These findings suggest that the advantage of REINFORCE is more pronounced in settings where larger changes to the initial pruning schedule are beneficial, while CMA-ES remains competitive when the learned schedules stay close to \linear{}. Complete results are provided in Appendix Table~\ref{tab:optimizers}.

\subsection{Transferability and Training Cost}
\label{sec:exp-transfer}

\textbf{Transferability.} We investigate whether learned pruning schedules generalize across different block sizes and instance families. To evaluate this, we adapt schedules trained from \linear{} to other configurations and measure their performance on validation instances, using \auto{} as a fallback when reduction stalls (Appendix Table~\ref{tab:transfer}).

The schedule learned on \textsc{medium}, which differs most from \linear{}, shows limited transferability. When applied at a smaller block size ($\beta=30$) or to the \textsc{hard} family, it fails to make progress on most instances, requiring the fallback schedule to complete the reduction. As a result, it performs worse than \linear{} in these settings. The schedule also transfers to a larger block size ($\beta=50$), where both standard pruning strategies experience substantial performance degradation, but its runtime remains higher than at its original training configuration. In contrast, the schedules learned on \textsc{hard} and \textsc{xl}, which remain close to \linear{} (Section~\ref{sec:exp-test}), generally perform within 10\% of linear pruning in configurations where it successfully reaches the target. However, they also lose performance when transferred to settings where reduction begins to stall. Overall, none of the transferred schedules achieves the same improvement as a schedule trained directly for the target configuration, suggesting that pruning schedules should be optimized separately for each instance family and block size.

\textbf{Training cost.} Although learned pruning reduces BKZ runtime, training requires substantially more computation than a single reduction. Each training run consists of $1000\times128$ roll=outs, with two BKZ executions per roll-out, for a total of 256{,}000 BKZ runs. Using 32 CPU cores, training takes approximately 70--80 minutes on \textsc{medium}, 10 hours on \textsc{hard}, and 20 hours on \textsc{xl} at $\beta=45$. Most of this time is spent evaluating the \auto{} reference schedule.

To assess when training becomes worthwhile, we estimate how many subsequent BKZ runs are needed for the runtime savings to offset the training cost. Based on the speedups reported in Table~\ref{tab:test}, the training compute is recovered after approximately $4\times10^6$ runs on \textsc{medium} and between $6\times10^6$ and $10^7$ runs on \textsc{hard}, depending on whether the comparison uses the baseline selected on validation instances or the fastest baseline observed on the test stream. These estimates indicate that runtime-based optimization is most beneficial when a configuration is reused extensively, such as in large-scale cryptanalytic experiments or repeated attack-cost evaluations. For individual lattice reductions, however, the computational cost of training is unlikely to be justified.




\section{Practical Guidelines for BKZ Pruning}
\label{sec:guidance}
Based on our experimental findings, we identify four practical guidelines for configuring enumeration-based BKZ in the regime considered in this work.

\begin{enumerate}
  \item \textbf{Joint Optimization of Block Size and Pruning Strategy.}
  The optimal block size varies considerably across pruning strategies, differing by as much as 25 in our experiments (Table~\ref{tab:envelope}). Moreover, a schedule that performs well at one block size may fail to reach the target at another (Section~\ref{sec:exp-grid}). Evaluating pruning strategies at a fixed block size, or comparing only against unpruned BKZ, can therefore substantially overstate their benefits (Section~\ref{sec:exp-test}).

\item \textbf{Linear Pruning as a Strong Baseline.}
Unlike \auto{}, which optimizes the cost of finding the shortest 
vector, BKZ only requires a sufficiently shorter vector to make 
progress. At suitably chosen block sizes, \linear{} outperforms 
\auto{} across all three instance families 
(Section~\ref{sec:exp-grid}). Moreover, the learned schedules 
remain close to \linear{} on the two larger families, suggesting 
that linear pruning provides a strong baseline and initialization, 
although this does not establish its proximity to optimality 
(Section~\ref{sec:exp-test}).

   \item \textbf{Beyond Enumeration-Centric Cost Models.}
  Under the best-performing schedules, LLL reduction and basis maintenance account for most of BKZ's runtime, with costs strongly associated with the number of inserted vectors. Consequently, a pruning schedule can achieve lower overall runtime despite exploring more enumeration nodes (Section~\ref{sec:exp-anatomy}). Effective optimization should therefore account for the complete reduction process rather than enumeration cost in isolation.
  
   \item \textbf{Runtime-Based Optimization and Amortization of Training Costs.}
  Our results show that policy-gradient optimization can improve BKZ performance using rewards derived from measured runtime and success. However, recovering the computational cost of training requires millions of subsequent BKZ runs (Sections~\ref{sec:exp-optimizers} and~\ref{sec:exp-transfer}). Furthermore, schedules may not transfer effectively between different BKZ tours, making retraining necessary when the reduction procedure changes (Section~\ref{sec:exp-native}). Runtime-based tuning is therefore most appropriate for configurations that will be evaluated repeatedly on the target implementation.

\end{enumerate}

\section{Related work}
\label{sec:related}
\textbf{Pruning and BKZ.}
The foundations of modern lattice enumeration pruning were established by \citet{gama2010extreme}, who introduced extreme pruning and numerical optimization of pruning schedules based on a continuous model of enumeration cost and success probability. \citet{chen2011bkz} subsequently incorporated these techniques into BKZ~2.0, alongside recursive pre-processing and simulation-based cost estimation. Later work improved both pruning optimization and lattice reduction strategies. \citet{aono2014faster} developed a more efficient method for computing optimized pruning coefficients, while \citet{aono2016improved} refined progressive BKZ using a more accurate cost simulator. Other studies investigated discrete pruning and its complexity~\citep{aono2017random,aono2018quantum}, including methods for selecting discrete-pruning parameters through cost simulation~\citep{luan2023lattice}.

Several works also examine how the choice of SVP oracle affects the performance of BKZ. \citet{albrecht2021lattice} study approximate enumeration oracles with relaxed success requirements and optimize pruning parameters within this framework. Other approaches improve the reduction procedure itself~\citep{albrecht2020faster,micciancio2016practical}. In particular, \citet{zhao2023practical} introduce a modified BKZ tour that skips multiple block positions between SVP calls, reducing their frequency. Our experiments demonstrate that pruning can complement this modification, with learned schedules providing additional improvements after retraining for the modified tour (Section~\ref{sec:exp-native}).

The pruning strategies distributed with \fplll{} are generated using \texttt{strategizer}~\citep{strategizer}, which incorporates measured computational costs when selecting pre-processing strategies, while pruning coefficients are optimized using models of enumeration cost and success probability. Our approach differs by learning the pruning coefficients directly from the measured runtime of complete BKZ reductions. This objective captures not only enumeration cost, but also the effects of pruning decisions on vector insertions, basis maintenance, and the number of tours required to reach the target. To the best of our knowledge, prior work has not learned pruning schedules directly from the end-to-end runtime of BKZ across training instances.

\textbf{Machine learning for lattice reduction and cryptanalysis.}
Recent studies have explored machine learning as an alternative to manually designed lattice reduction strategies. \citet{cheong2025investigating} train a transformer-based reinforcement learning policy to select BKZ block sizes, but report difficulties with convergence and generalization to higher dimensions. \citet{malhou2026discovering} use self-play to discover lattice reduction strategies based on the elementary operations of LLL, training on 8-dimensional lattices and demonstrating generalization up to dimension 32. Similarly, \citet{marchetti2025neural} develop an equivariant neural architecture that learns unimodular transformations through self-supervision, achieving performance comparable to LLL on lattices of dimension up to 8.

A separate line of research applies machine learning directly to cryptanalytic problems. The SALSA family of methods uses transformers to attack Learning with Errors (LWE) instances~\citep{wenger2022salsa,li2023salsapicante,li2023salsaverde,stevens2025salsafresca}, while \citet{wenger2025benchmarking} evaluate these approaches against classical attacks under comparable computational settings.

Recent advances in AI-assisted cryptanalysis have also demonstrated the potential of learned systems to discover new mathematical attacks. \citet{anthropic2026hawk} report an improved key-recovery attack against HAWK, a lattice-based signature candidate, discovered with the assistance of a frontier language model. More recently, \citet{anthropic2026galactic} introduce theoretical quantum algorithms for certain structured module-lattice problems, including variants related to the assumptions underlying standardized post-quantum cryptography. Although these algorithms improve asymptotic complexity in specific parameter regimes, they remain computationally infeasible for current ML-KEM and ML-DSA parameters~\citep{cirg2026assessment}. Whereas these works investigate new cryptanalytic techniques or mathematical weaknesses, our approach focuses on optimizing an existing classical lattice-reduction algorithm through measured execution costs. Rather than changing the underlying hardness assumptions or introducing a new attack, we learn the pruning schedules used by BKZ and evaluate their effect on the complete reduction process.

Unlike methods that learn reduction operations, adapt block sizes, or directly attack lattice problems, our approach retains the underlying BKZ algorithm and learns the pruning schedule used by its enumeration oracle. The policy selects a single schedule for each instance family and block size, rather than making sequential decisions during reduction. This narrower optimization problem allows us to improve an established lattice reduction algorithm without replacing its core operations, and to evaluate learned schedules on lattices of dimensions 80--120.

\textbf{Algorithm configuration and learned solver heuristics.}
Our approach is also related to algorithm configuration, where algorithm parameters are optimized using empirical performance measurements, including runtime~\citep{hutter2009paramils,hutter2011sequential,lopez2016irace,lindauer2022smac3,schede2022survey}. In particular, \citet{eggensperger2019pitfalls} highlight methodological challenges in runtime-based optimization and evaluation, motivating careful control of experimental conditions and separation of configuration selection from final testing.

Machine learning has also been used to improve classical optimization algorithms by learning decision-making heuristics. For example, learned branching strategies for mixed-integer programming and SAT solving~\citep{gasse2019exact,gupta2022lookback,kurin2020can} seek to improve solver performance beyond conventional heuristics. These methods face a similar challenge to pruning optimization: improvements in intermediate metrics do not necessarily translate into lower overall solving time. \citet{gupta2022lookback} also emphasize comparisons against classical heuristics tuned to the target instance distribution, motivating our evaluation against the fastest \fplll{} configuration across both pruning strategies and block sizes.

Our work builds on this broader perspective of empirical algorithm optimization, but focuses on the continuous, monotone pruning schedules used by BKZ. Rather than optimizing a proxy such as enumeration node counts, we train a Gaussian search distribution using paired runtime evaluations of complete reductions. This enables the learner to account for computational costs that are difficult to capture analytically, while preserving the structure of the underlying algorithm.

\section{Limitations}
\label{sec:limitations}
While our results demonstrate the potential of learning pruning schedules from measured BKZ runtime, several limitations remain regarding experimental scale, generalizability, and practical applicability.

\begin{itemize}
  \item \textbf{Hardware and implementation dependence.}
  All experiments were conducted on a single machine, primarily using \fpylll{}'s BKZ implementation. Since basis-maintenance costs depend on the implementation, the optimal pruning schedules may differ across systems. We additionally evaluate block-local LLL and, on \textsc{medium}, native C++ BKZ and the variant of
  \citet{zhao2023practical} (Sections~\ref{sec:exp-test} and~\ref{sec:exp-native}), but do not evaluate additional hardware.

  \item \textbf{Experimental scale.}
  Our experiments cover lattice dimensions 80--120 and block sizes whose fastest configurations lie between 30 and 45, within the enumeration-based BKZ regime. The extent to which these improvements generalize to larger lattices and cryptographically relevant block sizes remains unknown.

  \item \textbf{Transferability and training cost.}
  Our stateless policy learns a schedule for each instance family and block size, with limited transferability across configurations (Section~\ref{sec:exp-transfer}). Training requires approximately 1--20 hours on 32 cores per configuration, making it worthwhile primarily when schedules can be reused across many BKZ runs.

  \item \textbf{Cryptographic significance.}
    A constant-factor speedup $c$ would reduce a concrete attack-cost estimate by $\log_2 c$ bits if the improvement carried over to the complete attack. Our measured speedups of $1.06$--$1.28$ would correspond to approximately $0.08$--$0.36$ bits under this assumption. However, our experiments concern small SIS instances and enumeration-based BKZ, rather than the structured lattice parameters and sieving-based attack models relevant to deployed cryptographic schemes. Consequently, these results do not justify revising the security estimates of standardized ML-KEM or ML-DSA.

  \item \textbf{Scope of BKZ configurations.}
  Our main experiments use \fplll{}'s standard pruning strategies with a single enumeration per SVP call, without systematically incorporating other BKZ~2.0 optimizations such as early abort, randomized retries, recursive preprocessing, or per-call pruning optimization. Although we evaluate native BKZ with Gaussian-heuristic radius bounds and the jumping variant of \citet{zhao2023practical} on \textsc{medium} (Section~\ref{sec:exp-native}), their broader interactions with learned pruning remain unexplored.
\end{itemize}

\section{Conclusion}
\label{sec:conclusion}
We presented learning-based approach to optimizing BKZ pruning schedules directly from the measured runtime of lattice reduction. On SIS lattices of dimensions 80, 100, and 120, our learned schedules outperform the fastest conventional \fplll{} configurations by average factors of $1.28$, $1.14$, and $1.06$, respectively. Our experiments further demonstrate that policy-gradient optimization provides more consistent improvements than CMA-ES and random search in the primary optimization setting. The learned schedules also transfer to \fplll{}'s native C++ implementation and complement a recent BKZ variant that reduces the number of SVP calls, achieving a combined speedup of $2.98$ over the variant as originally published.

Beyond these improvements, our runtime analysis reveals that enumeration accounts for only a small fraction of BKZ's computational cost under the best-performing schedules, while basis maintenance dominates. Consequently, minimizing enumeration nodes alone does not necessarily minimize the overall runtime. On the larger instance families, the learned schedules remain close to linear pruning, highlighting the effectiveness of this simple strategy in the settings considered. These findings illustrate how learning from empirical performance can reveal computational trade-offs that analytical cost models do not fully capture. Viewed alongside recent AI-assisted advances in theoretical lattice cryptanalysis, our results highlight a complementary direction: improving the measurement and optimization of classical attack components. Although demonstrated here only for small, enumeration-based BKZ workloads, this approach may contribute to more accurate and empirically grounded cost estimates as its applicability to larger settings is established.
\subsubsection*{Broader Impact Statement}

Improvements in lattice reduction can lower the computational cost of cryptanalytic attacks and inform assessments of lattice-based cryptographic security. However, our results are limited to relatively small SIS instances and enumeration-based BKZ, and do not demonstrate an attack against deployed post-quantum cryptographic schemes or justify revising their security estimates. Our primary contribution is a reproducible methodology for evaluating and optimizing the empirical costs of classical lattice reduction, complementing ongoing theoretical analyses of the mathematical assumptions underlying post-quantum cryptography.

\bibliography{references}

@article{williams1992simple,
  title={Simple statistical gradient-following algorithms for connectionist reinforcement learning},
  author={Williams, Ronald J},
  journal={Machine Learning},
  volume={8},
  number={3-4},
  pages={229--256},
  year={1992},
  publisher={Springer}
}

@misc{anthropic2026galactic,
  author = {{Anthropic}},
  title = {Galactic Quasi-Polynomial Quantum Algorithms
           for Integral and Module Lattices},
  year = {2026},
  note = {Research preprint, November 2026},
  url = {https://github.com/anthropics/formal-math/blob/main/lattices/papers/01-quasi-polynomial-quantum-algorithms.pdf}
}

@misc{cirg2026assessment,
  author = {{Cryptography Incident Review Group}},
  title = {Initial Assessment of Anthropic's Findings
           on Lattice Cryptography},
  year = {2026},
  month = nov,
  url = {https://cirg.org/statements/1/}
}

@misc{anthropic2026hawk,
  author = {{Anthropic Frontier Red Team}},
  title = {Discovering Cryptographic Weaknesses with Claude},
  year = {2026},
  month = jul,
  url = {https://www.anthropic.com/research/discovering-cryptographic-weaknesses}
}

@article{hansen2001completely,
  title={Completely derandomized self-adaptation in evolution strategies},
  author={Hansen, Nikolaus and Ostermeier, Andreas},
  journal={Evolutionary Computation},
  volume={9},
  number={2},
  pages={159--195},
  year={2001}
}

@article{lenstra1982factoring,
  title={Factoring polynomials with rational coefficients},
  author={Lenstra, Arjen K and Lenstra, Hendrik W and Lov{\'a}sz, L{\'a}szl{\'o}},
  journal={Mathematische Annalen},
  volume={261},
  number={4},
  pages={515--534},
  year={1982},
  publisher={Springer}
}

@article{schnorr1994lattice,
  title={Lattice basis reduction: Improved practical algorithms and solving subset sum problems},
  author={Schnorr, Claus-Peter and Euchner, Martin},
  journal={Mathematical Programming},
  volume={66},
  number={1-3},
  pages={181--199},
  year={1994},
  publisher={Springer}
}

@inproceedings{gama2010extreme,
  title={Lattice enumeration using extreme pruning},
  author={Gama, Nicolas and Nguyen, Phong Q and Regev, Oded},
  booktitle={Annual International Conference on the Theory and Applications of Cryptographic Techniques (EUROCRYPT)},
  pages={257--278},
  year={2010},
  organization={Springer}
}

@inproceedings{chen2011bkz,
  title={{BKZ} 2.0: Better lattice security estimates},
  author={Chen, Yuanmi and Nguyen, Phong Q},
  booktitle={International Conference on the Theory and Application of Cryptology and Information Security (ASIACRYPT)},
  pages={1--20},
  year={2011},
  organization={Springer}
}

@article{ajtai1996generating,
  title={Generating hard instances of lattice problems},
  author={Ajtai, Mikl{\'o}s},
  journal={Proceedings of the Twenty-Eighth Annual ACM Symposium on Theory of Computing (STOC)},
  pages={99--108},
  year={1996}
}

@article{regev2009lattices,
  title={On lattices, learning with errors, random linear codes, and cryptography},
  author={Regev, Oded},
  journal={Journal of the ACM},
  volume={56},
  number={6},
  pages={1--40},
  year={2009}
}

@article{albrecht2015concrete,
  title={On the concrete hardness of Learning with Errors},
  author={Albrecht, Martin R and Player, Rachel and Scott, Sam},
  journal={Journal of Mathematical Cryptology},
  volume={9},
  number={3},
  pages={169--203},
  year={2015}
}

@article{fincke1985improved,
  title={Improved methods for calculating vectors of short length in a lattice, including a complexity analysis},
  author={Fincke, Ulrich and Pohst, Michael},
  journal={Mathematics of computation},
  volume={44},
  number={170},
  pages={463--471},
  year={1985}
}

@inproceedings{kannan1983improved,
  title={Improved algorithms for integer programming and related lattice problems},
  author={Kannan, Ravi},
  booktitle={Proceedings of the fifteenth annual ACM symposium on Theory of computing},
  pages={193--206},
  year={1983}
}

@inproceedings{schnorr1995attacking,
  title={Attacking the Chor-Rivest cryptosystem by improved lattice reduction},
  author={Schnorr, Claus-Peter and H{\"o}rner, Horst Helmut},
  booktitle={International Conference on the Theory and Applications of Cryptographic Techniques},
  pages={1--12},
  year={1995},
  organization={Springer}
}

@inproceedings{zhao2023practical,
  title={Practical improvements on BKZ algorithm},
  author={Zhao, Ziyu and Ding, Jintai},
  booktitle={International Symposium on Cyber Security, Cryptology, and Machine Learning},
  pages={273--284},
  year={2023},
  organization={Springer}
}

@misc{cheong2025investigating,
  title={Investigating Deep Reinforcement Learning for {BKZ} Lattice Reduction},
  author={Cheong, Sik Feng and Lim, Chu Wee and Ti, Yan Bo},
  year={2025},
  month={May},
  note={Technical report}
}

@article{luan2023lattice,
  title={Lattice Enumeration with Discrete Pruning: Improvements, Cost Estimation and Optimal Parameters},
  author={Luan, Luan and Gu, Chunxiang and Zheng, Yonghui and Shi, Yanan},
  journal={Mathematics},
  volume={11},
  number={3},
  pages={766},
  year={2023}
}

@article{malhou2026discovering,
  title={Discovering Lattice Reduction Strategies via Self-Play},
  author={Malhou, Mohamed and Lauter, Kristin and Perret, Ludovic},
  journal={arXiv preprint arXiv:2606.15301},
  year={2026}
}

@article{marchetti2025neural,
  title={Neural Lattice Reduction: A Self-Supervised Geometric Deep Learning Approach},
  author={Marchetti, Giovanni Luca and Cesa, Gabriele and Kumar, Pratik and Behboodi, Arash},
  journal={Transactions on Machine Learning Research},
  year={2025},
  note={arXiv:2311.08170}
}

@article{fawzi2022discovering,
  title={Discovering faster matrix multiplication algorithms with reinforcement learning},
  author={Fawzi, Alhussein and Balog, Matej and Huang, Aja and Hubert, Thomas and Romera-Paredes, Bernardino and Barekatain, Mohammadamin and Novikov, Alexander and Ruiz, Francisco J R and Schrittwieser, Julian and Swirszcz, Grzegorz and others},
  journal={Nature},
  volume={610},
  number={7930},
  pages={47--53},
  year={2022}
}

@misc{fplll,
  title={{fplll}, a lattice reduction library, {V}ersion 5.4.5},
  author={{The FPLLL development team}},
  year={2023},
  note={Available at \url{https://github.com/fplll/fplll}}
}

@misc{fpylll,
  title={{fpylll}, a {P}ython wrapper for the fplll lattice reduction library, {V}ersion 0.6.4},
  author={{The FPLLL development team}},
  year={2025},
  note={Available at \url{https://github.com/fplll/fpylll}}
}

@misc{strategizer,
  title={strategizer: {BKZ} 2.0 strategy search},
  author={Albrecht, Martin R. and Ducas, L{\'e}o and Stevens, Marc},
  note={Available at \url{https://github.com/fplll/strategizer}}
}

@phdthesis{chen2013reduction,
  title={R{\'e}duction de r{\'e}seau et s{\'e}curit{\'e} concr{\`e}te du chiffrement compl{\`e}tement homomorphe},
  author={Chen, Yuanmi},
  school={Universit{\'e} Paris 7},
  year={2013}
}

@inproceedings{aono2016improved,
  title={Improved Progressive {BKZ} Algorithms and their Precise Cost Estimation by Sharp Simulator},
  author={Aono, Yoshinori and Wang, Yuntao and Hayashi, Takuya and Takagi, Tsuyoshi},
  booktitle={Advances in Cryptology -- EUROCRYPT 2016},
  year={2016}
}

@inproceedings{micciancio2016practical,
  title={Practical, Predictable Lattice Basis Reduction},
  author={Micciancio, Daniele and Walter, Michael},
  booktitle={Advances in Cryptology -- EUROCRYPT 2016},
  year={2016}
}

@inproceedings{aono2017random,
  title={Random Sampling Revisited: Lattice Enumeration with Discrete Pruning},
  author={Aono, Yoshinori and Nguyen, Phong Q.},
  booktitle={Advances in Cryptology -- EUROCRYPT 2017},
  pages={65--102},
  year={2017}
}

@inproceedings{aono2018quantum,
  title={Quantum Lattice Enumeration and Tweaking Discrete Pruning},
  author={Aono, Yoshinori and Nguyen, Phong Q. and Shen, Yixin},
  booktitle={Advances in Cryptology -- ASIACRYPT 2018},
  year={2018}
}

@misc{aono2014faster,
  title={A Faster Method for Computing {G}ama-{N}guyen-{R}egev's Extreme Pruning Coefficients},
  author={Aono, Yoshinori},
  year={2014},
  howpublished={arXiv:1406.0342}
}

@inproceedings{albrecht2020faster,
  title={Faster Enumeration-Based Lattice Reduction: Root {H}ermite Factor $k^{1/(2k)}$ in Time $k^{k/8+o(k)}$},
  author={Albrecht, Martin R. and Bai, Shi and Fouque, Pierre-Alain and Kirchner, Paul and Stehl{\'e}, Damien and Wen, Weiqiang},
  booktitle={Advances in Cryptology -- CRYPTO 2020},
  year={2020}
}

@inproceedings{albrecht2021lattice,
  title={Lattice Reduction with Approximate Enumeration Oracles: Practical Algorithms and Concrete Performance},
  author={Albrecht, Martin R. and Bai, Shi and Li, Jianwei and Rowell, Joe},
  booktitle={Advances in Cryptology -- CRYPTO 2021},
  pages={732--759},
  year={2021}
}

@inproceedings{albrecht2019general,
  title={The General Sieve Kernel and New Records in Lattice Reduction},
  author={Albrecht, Martin R. and Ducas, L{\'e}o and Herold, Gottfried and Kirshanova, Elena and Postlethwaite, Eamonn W. and Stevens, Marc},
  booktitle={Advances in Cryptology -- EUROCRYPT 2019},
  year={2019}
}

@misc{salimans2017evolution,
  title={Evolution Strategies as a Scalable Alternative to Reinforcement Learning},
  author={Salimans, Tim and Ho, Jonathan and Chen, Xi and Sidor, Szymon and Sutskever, Ilya},
  year={2017},
  howpublished={arXiv:1703.03864}
}

@article{wierstra2014natural,
  title={Natural Evolution Strategies},
  author={Wierstra, Daan and Schaul, Tom and Glasmachers, Tobias and Sun, Yi and Peters, Jan and Schmidhuber, J{\"u}rgen},
  journal={Journal of Machine Learning Research},
  volume={15},
  number={27},
  pages={949--980},
  year={2014}
}

@article{sehnke2010parameter,
  title={Parameter-Exploring Policy Gradients},
  author={Sehnke, Frank and Osendorfer, Christian and R{\"u}ckstie{\ss}, Thomas and Graves, Alex and Peters, Jan and Schmidhuber, J{\"u}rgen},
  journal={Neural Networks},
  volume={23},
  number={4},
  pages={551--559},
  year={2010}
}

@article{hansen2009method,
  title={A Method for Handling Uncertainty in Evolutionary Optimization With an Application to Feedback Control of Combustion},
  author={Hansen, Nikolaus and Niederberger, Andr{\'e} S. P. and Guzzella, Lino and Koumoutsakos, Petros},
  journal={IEEE Transactions on Evolutionary Computation},
  volume={13},
  number={1},
  pages={180--197},
  year={2009}
}

@inproceedings{hutter2011sequential,
  title={Sequential Model-Based Optimization for General Algorithm Configuration},
  author={Hutter, Frank and Hoos, Holger H. and Leyton-Brown, Kevin},
  booktitle={Learning and Intelligent Optimization (LION 5)},
  year={2011}
}

@article{lindauer2022smac3,
  title={{SMAC3}: A Versatile {B}ayesian Optimization Package for Hyperparameter Optimization},
  author={Lindauer, Marius and Eggensperger, Katharina and Feurer, Matthias and Biedenkapp, Andr{\'e} and Deng, Difan and Benjamins, Carolin and Ruhopf, Tim and Sass, Ren{\'e} and Hutter, Frank},
  journal={Journal of Machine Learning Research},
  volume={23},
  number={54},
  pages={1--9},
  year={2022}
}

@article{hutter2009paramils,
  title={{ParamILS}: An Automatic Algorithm Configuration Framework},
  author={Hutter, Frank and Hoos, Holger H. and Leyton-Brown, Kevin and St{\"u}tzle, Thomas},
  journal={Journal of Artificial Intelligence Research},
  volume={36},
  pages={267--306},
  year={2009}
}

@article{lopez2016irace,
  title={The irace package: Iterated racing for automatic algorithm configuration},
  author={L{\'o}pez-Ib{\'a}{\~n}ez, Manuel and Dubois-Lacoste, J{\'e}r{\'e}mie and P{\'e}rez C{\'a}ceres, Leslie and Birattari, Mauro and St{\"u}tzle, Thomas},
  journal={Operations Research Perspectives},
  volume={3},
  pages={43--58},
  year={2016}
}

@article{eggensperger2019pitfalls,
  title={Pitfalls and Best Practices in Algorithm Configuration},
  author={Eggensperger, Katharina and Lindauer, Marius and Hutter, Frank},
  journal={Journal of Artificial Intelligence Research},
  volume={64},
  pages={861--893},
  year={2019}
}

@article{schede2022survey,
  title={A Survey of Methods for Automated Algorithm Configuration},
  author={Schede, Elias and Brandt, Jasmin and Tornede, Alexander and Wever, Marcel and Bengs, Viktor and H{\"u}llermeier, Eyke and Tierney, Kevin},
  journal={Journal of Artificial Intelligence Research},
  volume={75},
  pages={425--487},
  year={2022}
}

@inproceedings{wenger2022salsa,
  title={{SALSA}: Attacking Lattice Cryptography with Transformers},
  author={Wenger, Emily and Chen, Mingjie and Charton, Fran{\c{c}}ois and Lauter, Kristin},
  booktitle={Advances in Neural Information Processing Systems (NeurIPS)},
  year={2022}
}

@inproceedings{li2023salsapicante,
  title={{SALSA PICANTE}: A Machine Learning Attack on {LWE} with Binary Secrets},
  author={Li, Cathy Yuanchen and Sot{\'a}kov{\'a}, Jana and Wenger, Emily and Malhou, Mohamed and Garcelon, Evrard and Charton, Fran{\c{c}}ois and Lauter, Kristin},
  booktitle={ACM Conference on Computer and Communications Security (CCS)},
  pages={2606--2620},
  year={2023}
}

@inproceedings{li2023salsaverde,
  title={{SALSA VERDE}: A Machine Learning Attack on Learning with Errors with Sparse Small Secrets},
  author={Li, Cathy Yuanchen and Wenger, Emily and Allen-Zhu, Zeyuan and Charton, Fran{\c{c}}ois and Lauter, Kristin},
  booktitle={Advances in Neural Information Processing Systems (NeurIPS)},
  year={2023}
}

@article{stevens2025salsafresca,
  title={{SALSA FRESCA}: Angular Embeddings and Pre-Training for {ML} Attacks on Learning With Errors},
  author={Stevens, Samuel and Wenger, Emily and Li, Cathy Yuanchen and Nolte, Niklas and Saxena, Eshika and Charton, Fran{\c{c}}ois and Lauter, Kristin},
  journal={Transactions on Machine Learning Research},
  year={2025}
}

@inproceedings{wenger2025benchmarking,
  title={Benchmarking Attacks on Learning with Errors},
  author={Wenger, Emily and Saxena, Eshika and Malhou, Mohamed and Thieu, Ellie and Lauter, Kristin},
  booktitle={IEEE Symposium on Security and Privacy (S\&P)},
  pages={279--297},
  year={2025}
}

@inproceedings{gasse2019exact,
  title={Exact Combinatorial Optimization with Graph Convolutional Neural Networks},
  author={Gasse, Maxime and Ch{\'e}telat, Didier and Ferroni, Nicola and Charlin, Laurent and Lodi, Andrea},
  booktitle={Advances in Neural Information Processing Systems (NeurIPS)},
  year={2019}
}

@article{gupta2022lookback,
  title={Lookback for Learning to Branch},
  author={Gupta, Prateek and Khalil, Elias B. and Ch{\'e}telat, Didier and Gasse, Maxime and Bengio, Yoshua and Lodi, Andrea and Kumar, M. Pawan},
  journal={Transactions on Machine Learning Research},
  year={2022}
}

@inproceedings{kurin2020can,
  title={Can {Q}-Learning with Graph Networks Learn a Generalizable Branching Heuristic for a {SAT} Solver?},
  author={Kurin, Vitaly and Godil, Saad and Whiteson, Shimon and Catanzaro, Bryan},
  booktitle={Advances in Neural Information Processing Systems (NeurIPS)},
  year={2020}
}

@misc{industry2026pqc,
  author       = {{Joint Industry Statement}},
  title        = {Joint Statement on Transition to
                  Post-Quantum Cryptography},
  year         = {2026},
  month        = dec,
  howpublished = {\url{https://openai.com/index/joint-statement-post-quantum-cryptography/}},
  note         = {December 2, 2026}
}

@misc{nsa2026pqc,
  author       = {{National Security Agency}},
  title        = {{NSA} Advises Immediate Transition to
                  Post-Quantum Cryptography to Protect
                  National Security Systems},
  year         = {2026},
  month        = dec,
  howpublished = {\url{https://www.nsa.gov/Press-Room/Press-Releases-Statements/Press-Release-View/Article/4662430/nsa-advises-immediate-transition-to-post-quantum-cryptography-to-protect-nation/}},
  note         = {December 2, 2026}
}
\bibliographystyle{tmlr}

\appendix

\section{Hyperparameters}
\label{app:hyper}
Table~\ref{tab:hyper} summarizes the hyperparameters used for the experiments in Section~\ref{sec:exp-test}. Unless otherwise stated, these follow the defaults of our training implementation. The learning rate and policy parameterization were selected using the validation-based experiments described in Appendix~\ref{app:sweep}.

\begin{table}[h]
\caption{Hyperparameters of the policy-gradient learner used in the main experiments.}
\label{tab:hyper}
\begin{center}\small
\begin{tabular}{lp{0.62\textwidth}}
\toprule
schedule parameterization & Monotone, $R_0=1$, $R_i=R_{i-1}\,\sigma(\theta_i)$, with $\beta-1$ parameters\\
warm start & $\theta_0$ fitted to an \fplll{} schedule: \linear{}, the coordinate-wise median of \auto{} over the first-tour blocks of 20 instances, or \none{} (approximated by $R_i=0.99^i$)\\
policy & MLP with three hidden layers of 64 units, ReLU activations, and constant input; output weights initialized to zero and biases to $(\theta_0,\log\sigma_0)$; 12--14k parameters\\
initial log-std, clamp & $-1.5$, $[-4,0]$\\
optimizer, learning rate & Adam, $10^{-3}$, cosine decay to $10^{-4}$\\
iterations & 1000\\
rollouts per iteration & 128, each on a fresh instance, using 32 worker processes\\
reward & Eq.~\ref{eq:reward}, with $\lambda=2$\\
reference, fallback & \auto{} on the same basis; fallback to \auto{} after a pruned tour makes no change\\
baseline, advantages & Batch-mean baseline; advantages normalized by the batch standard deviation\\
entropy coefficient, gradient clip & $10^{-3}$, gradient norm clipped to 1.0\\
BKZ protocol & Maximum of 50 tours, squared radius $\|\textbf{b}^*_\kappa\|^2$, default \fpylll{} flags\\
checkpoint & Better of the final iterate and the iterate with the highest 10-iteration moving average of training reward, selected on 50 validation instances\\
\bottomrule
\end{tabular}
\end{center}
\end{table}

\section{Training Hyperparameter Selection}
\label{app:sweep}
\begin{figure}[h]
\begin{center}
\includegraphics[width=0.85\textwidth]{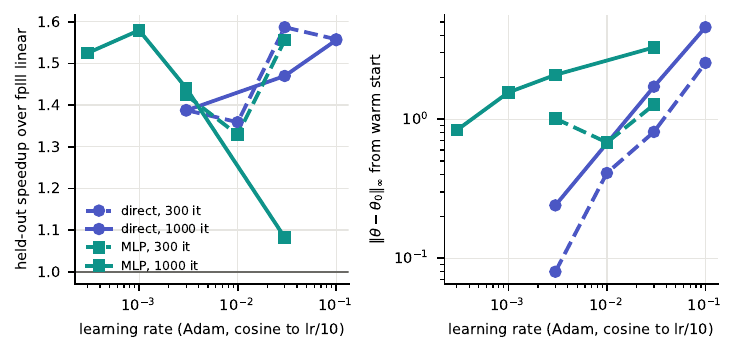}
\end{center}
\caption{Learning-rate sensitivity on \textsc{medium} at $\beta=40$, evaluated on validation instances. Left: speedup over \linear{}, using \auto{} as fallback. Right: distance from the initial schedule. Results compare the direct and MLP parameterizations after 300 and 1000 training iterations.}
\label{fig:sweep}
\end{figure}

Before training from \fplll{}'s pruning strategies, we conducted a hyperparameter sweep on \textsc{medium} at $\beta=40$ to identify settings that allow the policy to improve upon its initialization. The initial experiments used a fixed starting schedule, $R_i=((\beta-i)/\beta)^2$, and varied one factor at a time over 300 training iterations. We evaluated 24 configurations covering the learning rate and its schedule, sampling standard deviation, entropy regularization, batch size, initialization, schedule parameterization, and policy architecture. Promising configurations were subsequently trained for 1000 iterations using three independent seeds (Figure~\ref{fig:sweep} and Table~\ref{tab:stage2}).

The learning rate had the largest effect on optimization. With the direct parameterization, a learning rate of $3\cdot10^{-3}$ produced little movement from the initialization after 300 iterations ($\|\theta-\theta_0\|_\infty=0.08$). Increasing the learning rate to $3\cdot10^{-2}$ resulted in approximately ten times greater parameter movement and a $1.22$ times improvement over the starting schedule, with a 95\% interval of $[1.10,1.34]$. Increasing the sampling standard deviation, using a larger entropy bonus, doubling the batch size to 256, or keeping the learning rate constant did not provide further improvements. A six-knot spline parameterization also achieved performance comparable to the full $\beta-1$ parameter representation.

The MLP parameterization required a substantially smaller learning rate than the direct form. Since gradient updates to its output-layer weights are combined through the hidden activations, the same nominal learning rate can produce larger changes in the Gaussian parameters. At a learning rate of $3\cdot10^{-2}$, the MLP became unstable and converged toward excessively aggressive pruning schedules, whereas $10^{-3}$ provided stable optimization. We therefore selected the MLP with a learning rate of $10^{-3}$ for the main experiments, and used $3\cdot10^{-2}$ for the direct parameterization in the optimizer comparison of Section~\ref{sec:exp-optimizers}. A training run of 1000 iterations takes approximately 70--80 minutes on 32 CPU cores in this setting.

\begin{table}[h]
\caption{Second-stage hyperparameter evaluation on \textsc{medium} at $\beta=40$, using 1000 iterations and three seeds unless otherwise indicated. Schedules are evaluated without fallback on 50 validation instances. Values are means $\pm$ standard deviations across seeds. The ``vs start'' column reports speedup over the fixed initialization.}
\label{tab:stage2}
\begin{center}\small
\begin{tabular}{llrrrrr}
\toprule
policy & lr & vs \auto{} & vs \linear{} & vs start & $\max_i|R_i-R^{\mathrm{start}}_i|$ & break\\
\midrule
MLP    & $10^{-3}$        & $2.52\pm0.11$ & $1.64\pm0.08$ & $1.27\pm0.05$ & 0.14 & 0.99\\
direct & $10^{-1}$        & $2.46\pm0.03$ & $1.62\pm0.03$ & $1.26\pm0.02$ & 0.20 & 0.98\\
direct & $3\cdot10^{-2}$  & $2.34\pm0.07$ & $1.51\pm0.03$ & $1.18\pm0.03$ & 0.17 & 0.98\\
6 knots, direct & $3\cdot10^{-2}$ & $2.31\pm0.04$ & $1.54\pm0.03$ & $1.17\pm0.00$ & 0.16 & 0.99\\
direct & $3\cdot10^{-3}$ (one seed) & 2.26 & 1.49 & 1.15 & 0.04 & 1.00\\
MLP    & $3\cdot10^{-2}$  & $1.77\pm0.14$ & $1.15\pm0.13$ & $0.89\pm0.07$ & 0.14 & 0.92\\
\bottomrule
\end{tabular}
\end{center}
\end{table}

\section{Detailed Test Results}
\label{app:test}
Table~\ref{tab:test-full} provides the per-seed results underlying Table~\ref{tab:test}, together with two additional training configurations: \textsc{medium} at $\beta=30$, where \linear{} achieves its best performance, and \textsc{hard} at $\beta=30$, initialized from the median of \auto{}'s table.

We report two additional baseline comparisons. The first uses the fastest \fplll{} configuration observed on the test instances themselves, providing a more demanding post-hoc reference that is not used for model selection. The second compares learned schedules against \linear{} and \auto{} at the same block size, illustrating how fixed-block-size comparisons can overstate improvements. On \textsc{hard} at $\beta=30$, the learned schedule performs comparably to the best baseline. Moreover, the fixed \auto{}-median initialization performs as well as the learned schedule, indicating that the improvement over \auto{} at this block size is primarily attributable to the initialization rather than training.


\begin{table}[h]
\caption{Detailed performance of learned schedules on the test instances, reported as ranges across three training seeds. Brackets indicate the lowest lower bound and highest upper bound of the seeds' 95\% paired bootstrap confidence intervals. ``Best (val.)'' denotes the baseline selected on validation instances (Table~\ref{tab:envelope}), while ``best (test)'' is the fastest baseline observed on the test instances. The node column reports the ratio of enumeration nodes visited by best (val.) to those visited by the learned schedule. On \textsc{hard} at $\beta=30$, \linear{} breaks only 28\% of instances.}
\label{tab:test-full}
\begin{center}\scriptsize
\setlength{\tabcolsep}{2pt}
\begin{tabular}{@{}lrrllrrr@{}}
\toprule
cell & time (s) & break & vs best (val.) & vs best (test) & vs \linear{} & vs \auto{} & nodes\\
 & & & & & same $\beta$ & same $\beta$ & \\
\midrule
\textsc{medium}/40 & 0.138--0.140 & 0.93--0.98 & \linear{}@30: 1.28--1.30 [1.22, 1.34] & \auto{}@20: 1.21--1.22 [1.15, 1.26] & 1.55--1.58 & 2.59--2.63 & 0.44--0.68 \\
\textsc{medium}/30 & 0.146--0.148 & 0.93--0.96 & \linear{}: 1.21--1.22 [1.15, 1.28] & \auto{}@20: 1.14--1.15 [1.09, 1.21] & 1.21--1.22 & 1.50--1.52 & 0.7--0.86 \\
\textsc{hard}/45 & 1.25--1.28 & 1.00 & \linear{}: 1.12--1.16 [1.10, 1.19] & \linear{}@40: 1.07--1.10 [1.04, 1.14] & 1.12--1.16 & 3.18--3.27 & 2.9--3.7 \\
\textsc{hard}/30 & 1.43--1.45 & 1.00 & \linear{}@45: 0.99--1.00 [0.96, 1.03] & \linear{}@45: 0.99--1.00 [0.96, 1.03] & 3.28--3.31 & 1.18--1.19 & 4.4--5.4 \\
\textsc{xl}/45 & 3.73--3.79 & 1.00 & \linear{}: 1.05--1.07 [1.03, 1.10] & \linear{}: 1.05--1.07 [1.03, 1.10] & 1.05--1.07 & 2.32--2.36 & 1.3--1.8 \\
 
\bottomrule
\end{tabular}
\end{center}
\end{table}

\section{Checkpoint Selection}
\label{app:ckpt}

For each training run, we compare the final policy with the checkpoint achieving the highest 10-iteration moving average of training reward. Both are evaluated on 50 validation instances, and the checkpoint with the lower break-rate-adjusted runtime is selected for testing. Table~\ref{tab:ckpt} reports the results of this comparison.

\begin{table}[h]
\caption{Break-rate-adjusted runtime (s) and success rate of the best-scoring and final checkpoints on 50 validation instances. The better checkpoint is selected for evaluation on the test stream.}
\label{tab:ckpt}
\begin{center}\small
\begin{tabular}{llrrrrrl}
\toprule
cell & warm start & seed & best: time & break & final: time & break & chosen\\
\midrule
\textsc{medium}/40 & linear & 1 & 0.185 & 0.94 & 0.198 & 0.90 & best \\
\textsc{medium}/40 & linear & 2 & 0.178 & 1.00 & 0.180 & 0.98 & best \\
\textsc{medium}/40 & linear & 3 & 0.173 & 1.00 & 0.177 & 1.00 & best \\
\textsc{medium}/40 & auto-median & 1 & 0.197 & 1.00 & 0.197 & 1.00 & final \\
\textsc{medium}/40 & auto-median & 2 & 0.202 & 0.92 & 0.191 & 0.98 & final \\
\textsc{medium}/40 & auto-median & 3 & 0.174 & 0.94 & 0.165 & 0.94 & final \\
\textsc{medium}/40 & none & 1 & 0.182 & 1.00 & 0.177 & 0.98 & final \\
\textsc{medium}/40 & none & 2 & 0.177 & 0.98 & 0.177 & 1.00 & final \\
\textsc{medium}/40 & none & 3 & 0.171 & 0.96 & 0.176 & 1.00 & best \\
\textsc{medium}/30 & linear & 1 & 0.160 & 0.88 & 0.146 & 0.98 & final \\
\textsc{medium}/30 & linear & 2 & 0.179 & 0.86 & 0.161 & 0.94 & final \\
\textsc{medium}/30 & linear & 3 & 0.162 & 0.92 & 0.145 & 1.00 & final \\
\textsc{hard}/45 & linear & 1 & 1.243 & 1.00 & 1.222 & 1.00 & final \\
\textsc{hard}/45 & linear & 2 & 1.241 & 1.00 & 1.241 & 1.00 & best \\
\textsc{hard}/45 & linear & 3 & 1.261 & 1.00 & 1.299 & 1.00 & best \\
\textsc{hard}/30 & auto-median & 1 & 1.427 & 1.00 & 1.415 & 1.00 & final \\
\textsc{hard}/30 & auto-median & 2 & 1.431 & 1.00 & 1.470 & 1.00 & best \\
\textsc{hard}/30 & auto-median & 3 & 1.367 & 1.00 & 1.430 & 1.00 & best \\
\textsc{xl}/45 & linear & 1 & 3.796 & 1.00 & 3.909 & 1.00 & best \\
\textsc{xl}/45 & linear & 2 & 3.856 & 1.00 & 3.724 & 1.00 & final \\
\textsc{xl}/45 & linear & 3 & 3.847 & 1.00 & 3.859 & 1.00 & best \\
 
\bottomrule
\end{tabular}
\end{center}
\end{table}

\section{Detailed Optimizer Comparison}
\label{app:optimizers}

Table~\ref{tab:optimizers} provides the complete results of the optimizer comparison in Section~\ref{sec:exp-optimizers}, including the REINFORCE parameterizations, CMA-ES, and random search. All methods are initialized from \linear{} and use the same budget of 128 rollouts per iteration. We report runtime, break rate, and speedup relative to the fastest conventional \fplll{} configurations selected on validation and test instances.

\begin{table}[h]
\caption{Detailed optimizer results on the test stream (500 instances for \textsc{medium} and 300 for \textsc{hard}). Results are reported as ranges across training seeds, with confidence interval bounds defined as in Table~\ref{tab:test}. All methods start from \linear{} and use 128 rollouts per iteration.}
\label{tab:optimizers}
\begin{center}\scriptsize
\setlength{\tabcolsep}{3pt}
\begin{tabular}{llrrrrll}
\toprule
cell & optimizer & seeds & iterations & time (s) & break & vs best (validation) & vs best (test)\\
\midrule
\textsc{medium}/40 & REINFORCE, MLP & 3 & 1000 & 0.136--0.138 & 0.93--0.98 & 1.28--1.30 [1.23, 1.34] & 1.21--1.22 [1.15, 1.26] \\
\textsc{medium}/40 & REINFORCE, direct & 3 & 1000 & 0.135--0.139 & 0.97--0.98 & 1.28--1.31 [1.23, 1.36] & 1.20--1.24 [1.16, 1.28] \\
\textsc{medium}/40 & CMA-ES & 3 & 1000 & 0.140--0.156 & 0.82--0.95 & 1.13--1.27 [1.07, 1.32] & 1.07--1.19 [1.01, 1.24] \\
\textsc{medium}/40 & random search & 3 & 1000 & 0.203--0.212 & 1.00 & 0.83--0.87 [0.81, 0.89] & 0.79--0.82 [0.76, 0.84] \\
\midrule
\textsc{hard}/45 & REINFORCE, MLP & 3 & 1000 & 1.270--1.317 & 1.00 & 1.12--1.16 [1.09, 1.19] & 1.07--1.11 [1.03, 1.14] \\
\textsc{hard}/45 & CMA-ES & 2 & 500 & 1.296--1.354 & 0.99 & 1.09--1.14 [1.05, 1.17] & 1.04--1.08 [1.00, 1.12] \\
 
\bottomrule
\end{tabular}
\end{center}
\end{table}

\section{Cross-Configuration Transfer}
\label{app:transfer}

We evaluate whether pruning schedules learned for one configuration can be reused at different block sizes or on other instance families. Each schedule is adapted to the target block size using the interpolation procedure of Section~\ref{sec:method-mdp} and evaluated on 50 validation instances, with \auto{} used as fallback if reduction stalls. Table~\ref{tab:transfer} reports the resulting runtimes, relative performance, and frequency of fallback.

The results show that transferability depends strongly on the target configuration. Schedules learned on \textsc{medium} at $\beta=40$ frequently require fallback when transferred to smaller blocks or to \textsc{hard}. They perform better at $\beta=50$ relative to the standard pruning strategies, although their absolute runtime remains higher than at the original training configuration. Schedules learned on \textsc{hard} and \textsc{xl} generally transfer more reliably, consistent with their smaller deviations from \linear{}. However, none of these results establishes that a schedule optimized for one configuration will retain its advantage in another.

\begin{table}[h]
\caption{Cross-configuration transfer of learned schedules, evaluated on 50 validation instances with \auto{} as fallback. Values are ranges across three training seeds. ``Fallback'' indicates the fraction of instances on which the transferred schedule stalled and \auto{} completed the reduction. For comparison, schedules trained directly in the target configuration achieve speedups over \linear{} of 1.5--1.7 on \textsc{medium}/40, 1.05--1.11 on \textsc{hard}/45, and 1.09--1.11 on \textsc{xl}/45, measured on the same validation instances.}
\label{tab:transfer}
\begin{center}\small
\begin{tabular}{llrrrr}
\toprule
trained at & evaluated at & time (s) & vs \linear{} & vs \auto{} & fallback\\
\midrule
\textsc{medium}/40 & \textsc{medium}/30 & 0.18--0.24 & 0.75--0.97 & 0.98--1.28 & 0.66--0.86\\
\textsc{medium}/40 & \textsc{medium}/50 & 0.16--0.21 & 4.0--4.8 & 32--40 & 0.00\\
\textsc{medium}/40 & \textsc{hard}/45   & 2.1--2.5   & 0.49--0.59 & 1.50--1.78 & 0.86--0.98\\
\midrule
\textsc{hard}/45 & \textsc{hard}/35   & 1.59--1.69 & 0.84--0.91 & 0.79--0.84 & 0.72--0.76\\
\textsc{hard}/45 & \textsc{hard}/40   & 1.28--1.34 & 0.90--1.00 & 1.10--1.22 & 0.10--0.16\\
\textsc{hard}/45 & \textsc{medium}/40 & 0.17--0.19 & 1.07--1.15 & 1.68--1.77 & 0.00\\
\textsc{hard}/45 & \textsc{xl}/45     & 3.4--3.7   & 0.97--1.08 & 2.10--2.34 & 0.00\\
\midrule
\textsc{xl}/45 & \textsc{xl}/40   & 4.4--4.5   & 0.99--1.02 & 1.01--1.03 & 0.00--0.02\\
\textsc{xl}/45 & \textsc{hard}/45 & 1.3--1.4   & 0.98--1.04 & 3.01--3.11 & 0.00\\
\bottomrule
\end{tabular}
\end{center}
\end{table}

\end{document}